\ifdefined\kanjiskip
  \PassOptionsToPackage{dvipdfmx}{graphicx}
  \PassOptionsToPackage{dvipdfmx}{hyperref}
\fi

\documentclass[aps,prx,reprint,superscriptaddress,longbibliography,floatfix]{revtex4-2}
\usepackage{amsmath,amssymb,bm,braket}
\usepackage{graphicx}
\usepackage[colorlinks=true,linkcolor=blue,citecolor=blue,urlcolor=blue]{hyperref}

\begin{document}

\title{Unified description of resonant x-ray spectroscopy\\ in terms of the complete multipole basis}

\author{Hiroaki Kusunose}
\email{hk@meiji.ac.jp}
\affiliation{Department of Physics, Meiji University, Kawasaki 214-8571, Japan}
\author{Masaichiro Mizumaki}
\affiliation{Faculty of Science, Kumamoto University, Kumamoto 860-8555, Japan}

\date{\today}

\begin{abstract}
We present a unified description of resonant x-ray spectroscopies---x-ray absorption (XAS), resonant elastic scattering (RXS), resonant inelastic scattering (RIXS), and resonant x-ray emission (RXES)---in terms of the complete multipole basis consisting of electric, magnetic, electric toroidal, and magnetic toroidal multipoles.
Within the fast-collision and idealized-scattering-length approximations, the amplitudes and intensities are scalar products of geometric tensors, fixed by the experimental configuration, and electronic tensors, determined by the material.
The electronic tensors are expanded in the complete multipole basis with coefficients given in closed form by $6j$ and $9j$ symbols, which determine the observable multipoles.
The spatial-inversion and time-reversal properties of the geometric tensors fix the types of the observed multipoles, and combinations of the $j_\pm$ edges yield sum rules that separate spinless and spinful components. RIXS gives access to dynamical correlation functions of the multipoles.
In core-final-state RXES, the emission process acts as an analyzer of the orientation and alignment of the core hole, which gives access to higher-rank multipoles invisible in XAS and RXS.
We give the RXES expansion coefficients in closed form for an arbitrary core level and for channels including E1-E2, which generalizes the work of van Veenendaal, Carra, and Thole, and we identify the terms that are forbidden in XAS but appear in RXES as toroidal multipoles.
Finally, we show that existing sum rules and effective operators correspond to specific components of the complete multipole basis.
\end{abstract}

\maketitle

\section{Introduction}\label{sec:intro}
Resonant x-ray spectroscopy at core absorption edges is an element- and orbital-selective probe of the anisotropy of the electron distribution at atomic sites~\cite{deGroot2008,Stohr2006,vanderLaan2014}.
Dichroism in x-ray absorption (XAS), such as x-ray magnetic circular dichroism (XMCD)~\cite{Thole1985,Schutz1987,Carra1990,Chen1995}, x-ray magnetic linear dichroism (XMLD)~\cite{vanderLaan1986,Kuiper1993}, and x-ray natural circular dichroism (XNCD)~\cite{Goulon1998,Natoli1998,Carra2000}, together with resonant elastic x-ray scattering (RXS)~\cite{Gibbs1988,Hannon1988,Dmitrienko1983,Carra1994,Dmitrienko2005,Murakami2017}, resonant inelastic x-ray scattering (RIXS)~\cite{Kotani2001,Ament2011}, and resonant x-ray emission spectroscopy (RXES)~\cite{Carra1995,Krisch1995,Glatzel2005,Fukui2001,Braicovich2002,Braicovich2003}, has been widely used to observe magnetic order~\cite{Gibbs1988,Hannon1988}, orbital order~\cite{Murakami1998,Paolasini1999,Nakao2001,Paixao2002,Kuramoto2009,Santini2009}, and electronic orders that break both spatial inversion and time reversal~\cite{Goulon2002,Kubota2004,Sessoli2015,Hayashida2026,Arima2005,Scagnoli2011,Spaldin2008}.

The anisotropy of the electron distribution is expressed by multipoles.
For single-centered electron systems, the four types of multipoles---electric ($Q$), magnetic ($M$), magnetic toroidal ($T$), and electric toroidal ($G$)---have been shown to form a complete orthogonal basis of the operator space, the complete multipole basis~\cite{Kusunose2020}.
Together with the point-group classification of multipoles and their correspondence to responses~\cite{Hayami2018,Hayami2024}, the complete multipole basis has become a common language for augmented multipole orders including toroidal multipoles~\cite{Kuramoto2009,Spaldin2008}.

The quantities measured by x-ray spectroscopy, however, have so far been expressed by different operators in different works.
The E1 XMCD sum rules are written in terms of $\langle L_z\rangle$, $\langle S_z\rangle$, and $\langle T_z\rangle$~\cite{Thole1992,Carra1993}, which van der Laan generalized using coupled tensors~\cite{vanderLaan1996,vanderLaan1998a,vanderLaan1998b,Yamasaki2025}.
For the E1-E2 interference (XNCD and related effects), Carra, Jerez, and Marri and Goulon \textit{et al.} used effective operators constructed from the position vector $\bm{n}=\bm{r}/r$ and the orbital angular momentum $\bm{L}$~\cite{Carra2003,Marri2004,Goulon2003,Carra2000}.
Di Matteo \textit{et al.} assigned the scattering tensor to electric and magnetic multipoles characterized by their inversion and time-reversal properties~\cite{DiMatteo2005}, whereas Lovesey \textit{et al.} used the atomic multipoles $\langle T^K_Q\rangle$~\cite{Lovesey2005}.
The relations among these operators are not transparent, and they do not form an orthogonal complete set.
This has led to identification problems, such as whether XNCD measures $l_zt_z$ or an electric toroidal quadrupole, and the treatment of quantities in which spin and orbital degrees of freedom are entangled (spinful quantities) has not been unified.

In this paper, using the complete multipole basis as a common language, we show the following:
(i) \textit{Unified description}: the amplitudes or intensities of XAS, RXS, RIXS, and RXES are all written as scalar products $\sum_{lm}(-1)^mG_{l,-m}W_{lm}$ of a geometric tensor $G_{lm}$ and an electronic tensor $W_{lm}$.
(ii) \textit{Expression in the complete multipole basis}: the electronic tensor $W_{lm}$ is expanded in the complete multipole basis $X_{lm}^{(s)}(k)$, and the expansion coefficient $\alpha$, obtained in closed form, narrows down the candidates of observable multipoles. The inversion and time-reversal properties of the geometric tensor fix the types of the observable multipoles.
(iii) \textit{Separation of spinless and spinful components}: combining the intensities at the $j_+$ and $j_-$ edges separates the two~\cite{Yamasaki2025}, and sum rules are obtained for all four types $Q$, $M$, $T$, and $G$.
(iv) \textit{RXES}: the emission process acts as an ``analyzer'' of the core-hole distribution, and its rank-$l_A\ge1$ components are known to make higher-rank multipoles invisible in XAS and RXS observable~\cite{Carra1995,Braicovich2003,Borgatti2004}.
We generalize the coupled-tensor expansion given by van Veenendaal, Carra, and Thole (VCT)~\cite{vanVeenendaal1996} for the rare-earth $L_3M_5$ resonance to an arbitrary core level $(l_c,j)$ and to the E1-E1, E2-E2, and E1-E2 channels. We further identify the components that are forbidden in XAS but appear in RXES as toroidal multipoles and give their selection rules.
(v) \textit{Position of existing theories}: the quantities represented by existing sum rules and effective operators are all identified as specific components of the complete multipole basis, which also resolves the identification problem of XNCD.

The paper is organized as follows.
In Sec.~\ref{sec:start} we introduce the resonant amplitude and the two approximations, and summarize the differences among XAS, RXS, RIXS, and RXES.
In Sec.~\ref{sec:geom} we write the amplitude as a scalar product of geometric and electronic tensors and expand the electronic tensor in the complete multipole basis.
From this expansion we discuss the types of observable multipoles and the separation of spinless and spinful components, and derive the XAS sum rules and the multipole correlation functions measured by RIXS.
In Sec.~\ref{sec:rxes} we derive the recoupling formula for RXES and the new selection rules.
In Sec.~\ref{sec:table} we discuss the selection rules and the correspondence with existing theories.
Section~\ref{sec:summary} summarizes the paper.
Details of the derivations are given in the Appendices.

\section{Resonant amplitude}\label{sec:start}

\subsection{Resonant processes and the Kramers--Heisenberg formula}
At an absorption edge, the process in which the absorption of an incident photon $(\bm{k},\omega,\bm{\epsilon})$ creates a hole in core level 1 (intermediate state) and the hole is subsequently filled with the emission of a photon $(\bm{k}',\omega',\bm{\epsilon}')$ is resonantly enhanced.
If the hole is filled by a valence electron, the process is RXS ($\ket{f}=\ket{i}$) or RIXS ($\ket{f}\neq\ket{i}$); if it is filled by an electron of another core level 2, the process is RXES.
XAS is also included in this framework as forward elastic scattering (optical theorem)~\cite{deGroot2008,Kotani2001,Ament2011}.
In all cases the amplitude is given by the Kramers--Heisenberg (KH) formula~\cite{Kramers1925,Dirac1927},
\begin{align}
F_{fi}=\sum_{l_1,l_2}\sum_{m}
\frac{\braket{f|t^\dagger_{l_2}(\bm{k}',\bm{\epsilon}')|m}\braket{m|t_{l_1}(\bm{k},\bm{\epsilon})|i}}
{E_i+\hbar\omega-E_m+i\Gamma_m/2},
\label{eq:KHD}
\end{align}
where only the resonant term is retained; the scattering length is $f_{\rm res}\simeq-r_0m\omega\omega'F_{fi}$ (Appendix~\ref{app:KHD}).
The symbols are summarized in Table~\ref{tab:sym}.

\begin{table}[tb]
\caption{Symbols used in Eq.~(\ref{eq:KHD}) and in this section.}
\label{tab:sym}
\begin{ruledtabular}
\begin{tabular}{p{0.22\columnwidth}p{0.73\columnwidth}}
Symbol & Meaning\\
\hline
$\bm{k},\ \omega,\ \bm{\epsilon}$ & Wave vector, frequency, and polarization of the incident photon (complex unit vector with $\bm{\epsilon}^*\cdot\bm{\epsilon}=1$, $\bm{\epsilon}\cdot\bm{k}=0$)\\
$\bm{k}',\ \omega',\ \bm{\epsilon}'$ & The same quantities for the emitted photon\\
$\ket{i}$, $\ket{m}$, $\ket{f}$ & Initial state (core fully occupied), intermediate state (hole in core level 1), and final state; all are many-electron states\\
$E_i,\ E_m,\ \Gamma_m$ & Energies of the initial and intermediate states and lifetime width of the intermediate state\\
$l_1,\ l_2\in\{1,2\}$ & Multipole ranks of the absorption and emission transitions (1: E1, 2: E2)\\
$t_l,\ t^\dagger_l$ & E$l$ transition operators absorbing and emitting a photon\\
$\hat{Q}^{(\mathrm{orb})}_{lm}$ & Orbital electric multipole \\
& $\sqrt{4\pi/(2l+1)}\,r^lY_{lm}(\hat{\bm{r}})$\\
$g^{(l)}_m,\ c_l$ & Polarization and wave-vector part of the transition operator (rank-$l$ spherical tensor) and numerical factor\\
$\ket{jm_c}$, & One-electron orbital of core level 1\\
$\,\, j_\pm=l_c\pm1/2$ & \quad($l_c$: orbital angular momentum)\\
$\hat{P}_j$ & Projector onto the $j$ multiplet of core level 1\\
$E_j,\ \Gamma_j$ & Resonance energy of the $j$ edge and lifetime width of the core hole\\
\end{tabular}
\end{ruledtabular}
\end{table}

\subsection{Transition operators and core projectors}
The first two terms in the expansion of $e^{i\bm{k}\cdot\bm{r}}$ give the E1 and E2 transition operators $t_1=\bm{\epsilon}\cdot\bm{r}$ and $t_2=(i/2)(\bm{\epsilon}\cdot\bm{r})(\bm{k}\cdot\bm{r})$, where $\bm{r}$ is summed over all electrons.
E2 is smaller than E1 by a factor of order $kr_c$, with $r_c$ the extent of the core orbital, and the M1 transition, which appears at the same order of the expansion, vanishes between core and valence states (Appendix~\ref{app:multipole}).
Higher-order terms (E3, M2, \dots) are smaller by further powers of $kr_c$~\cite{Juhin2019} and are neglected throughout.

In terms of spherical components, the absorption and emission operators are written with the rank-$l$ electric multipole operator $\hat{Q}^{(\mathrm{orb})}_{lm}$ as
\begin{align}
&
t_l=c_l\sum_{m}(-1)^m\,g^{(l)}_{-m}\,\hat{Q}^{(\mathrm{orb})}_{lm},
\notag\\
&
t^\dagger_l=c_l^*\sum_m(-1)^m\,\bar{g}'^{(l)}_{-m}\,\hat{Q}^{(\mathrm{orb})}_{lm},
\notag\\
&
(g^{(1)}_m,c_1)=(\epsilon_m,1),\quad
(g^{(2)}_m,c_2)=\Bigl([\bm{\epsilon}\otimes\bm{k}]^{(2)}_m,\frac{i}{\sqrt{6}}\Bigr),
\notag\\
&
\bar{g}'^{(l)}_m\equiv(-1)^m g'^{(l)*}_{-m},
\label{eq:tl}
\end{align}
which separate into the part determined by the experimental configuration, $g^{(l)}_m$, and the part determined by the material, $\hat{Q}^{(\mathrm{orb})}_{lm}$.
Here $[a_{l_1}\otimes b_{l_2}]^{(l)}_m=\sum_{m_1m_2}C_{l_1m_1,l_2m_2}^{lm}a_{l_1m_1}b_{l_2m_2}$, and $g'(\bm{k}',\bm{\epsilon}')$ is obtained from $g(\bm{k},\bm{\epsilon})$ by $\bm{k},\bm{\epsilon}\to\bm{k}',\bm{\epsilon}'$; the convention for spherical components is given in Appendix~\ref{app:multipole}.
The factor $i$ in $c_2$ is important to determine the time-reversal parity of the E1-E2 interference.
The sum over $l_1,l_2$ covers the four channels E1-E1, E1-E2, E2-E1, and E2-E2; E1-E2 and E2-E1 survive only when the site lacks inversion symmetry and shells of different parity are mixed in the valence states~\cite{Goulon1998,Natoli1998,Goulon2002} (Sec.~\ref{subsec:approx}).

Since the spin-orbit splitting of core level 1 is large, its orbitals are specified by $\ket{jm_c}$ ($j_\pm=l_c\pm 1/2$), and the $j_+$ edge ($L_3$, $M_5$, etc.) and the $j_-$ edge ($L_2$, $M_4$, etc.) are selected by the incident energy~\cite{vanderLaan1998a}.
The projector onto the $j$ multiplet is
\begin{align}
&
\hat{P}_j=\sum_{m_c}\ket{jm_c}\bra{jm_c},
\notag\\
&
\hat{P}_{j_+}=\frac{l_c+1+\bm{l}\cdot\bm{\sigma}}{2l_c+1},\qquad
\hat{P}_{j_-}=\frac{l_c-\bm{l}\cdot\bm{\sigma}}{2l_c+1},
\label{eq:Ppm}
\end{align}
(Appendix~\ref{app:proj}); the $j_\pm$ edges differ only in the coefficient of $\bm{l}\cdot\bm{\sigma}$.
This is the key to separating spinless and spinful components (Sec.~\ref{subsec:PT}).

\subsection{Scattering amplitude and two approximations}\label{subsec:approx}
Following Lovesey \textit{et al.}~\cite{Lovesey1997,Lovesey1996,Lovesey2005}, we introduce two approximations:
(1) the \textit{fast-collision approximation} (the name follows Ref.~\cite{Luo1993}), in which the many-body states with one core hole and one additional electron in the valence shell are approximated by the $j$-multiplet states $\ket{jm_c}$ of the core hole;
(2) the \textit{idealized scattering length approximation}, in which $E_m-E_i\simeq E_j$ and $\Gamma_m\simeq\Gamma_j$, so that the denominator is a constant independent of $m_c$.
The sum over intermediate states then becomes $\hat{P}_j$, and
\begin{align}
F_{fi}&\simeq R_j(\omega)\sum_{l_1,l_2}\braket{f|t^\dagger_{l_2}\hat{P}_j\,t_{l_1}|i}
\notag\\
&
=R_j(\omega)\sum_{l_1,l_2}c^*_{l_2}c_{l_1}\sum_{m_1m_2}(-1)^{m_1+m_2}\,\bar{g}'^{(l_2)}_{-m_2}g^{(l_1)}_{-m_1}
\notag\\&\hspace{3cm}\times
\braket{f|\hat{Q}^{(\mathrm{orb})}_{l_2m_2}\hat{P}_j\hat{Q}^{(\mathrm{orb})}_{l_1m_1}|i},
\label{eq:master}
\end{align}
with $R_j(\omega)=1/(\hbar\omega-E_j+i\Gamma_j/2)$.
This is the starting point of this paper: it is a product of the energy factor $R_j$, the factor $\bar{g}'g$ that depends only on polarizations and wave vectors (the geometric tensor of Sec.~\ref{sec:geom}), and the matrix element that depends only on the material (the electronic tensor of Sec.~\ref{sec:geom}).

The two approximations are good when the multiplet splitting of the intermediate states, caused by the interaction between the core hole and the valence electrons, is smaller than $\Gamma_j$ or $|\hbar\omega-E_j|$.
For quantities integrated over the whole edge, the sum over intermediate states is complete, so that the same operators appear irrespective of the approximations; this is the basis of the sum rules~\cite{Carra1994}.
The error is large when the core-valence exchange interaction mixes $j_\pm$, as at the $L_{2,3}$ edges of light $3d$ elements.
If only E1-E1 and E2-E2 are considered, the valence shell may be restricted to a single shell $nL$.
However, E1 connects the core to shells with $L=l_c\pm1$ and E2 to shells with $L=l_c,\ l_c\pm2$, which never coincide.
Therefore, for the E1-E2 and E2-E1 interference terms to survive, the valence states must be linear combinations of shells of different parity, such as $4p$ and $3d$ at a $K$ edge or $5d$ and $4f$ at a rare-earth $L_{2,3}$ edge~\cite{Krisch1995}.
Such hybridization occurs for atoms not located at an inversion center~\cite{Goulon1998,Goulon2002,Kubota2004}; in this case, the radial integrals are taken to be constants for each shell.
In the following, the valence shell connected to the core by the absorption operator $\hat{Q}^{(\mathrm{orb})}_{l_1}$ is denoted by $L_1$ and that connected by the emission operator $\hat{Q}^{(\mathrm{orb})}_{l_2}$ by $L_2$ ($L_1=L_2=L$ for a single shell in E1-E1 and E2-E2).

The operator $\hat{Q}^{(\mathrm{orb})}_{l_2}\hat{P}_j\hat{Q}^{(\mathrm{orb})}_{l_1}$ is thus at the heart of all resonant processes; the processes differ only in the states between which it is sandwiched and in what is summed over, as described shortly.

\subsection{X-ray spectroscopic processes}\label{sec:proc}
\begin{figure*}[t!]
\centering
\includegraphics[width=0.7\linewidth,trim=8 595 5 11,clip]{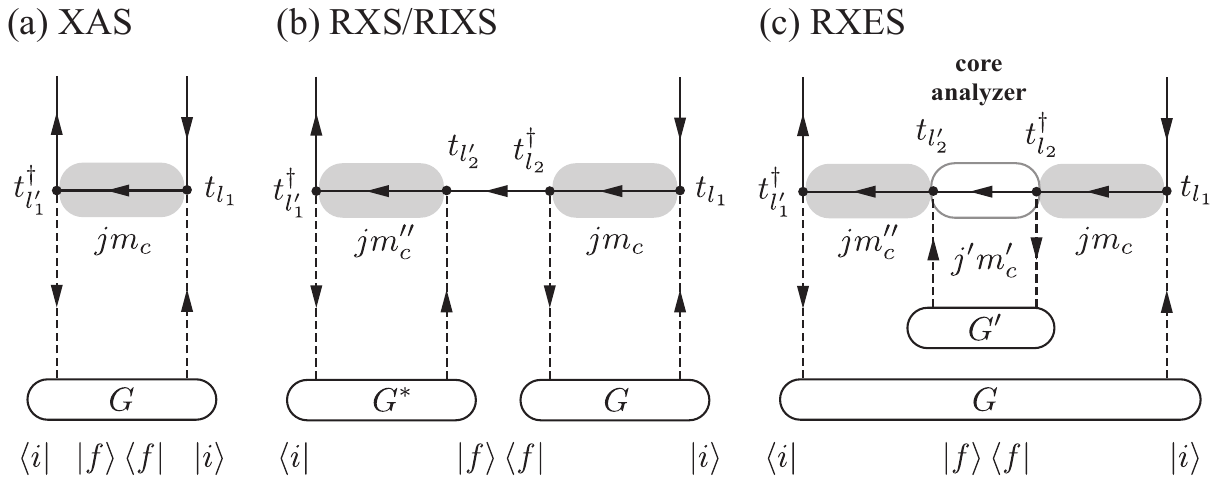}
\caption{Feynman diagrams for the intensities of resonant x-ray spectroscopic processes.
The right half represents the amplitude and the left half its complex conjugate.
Solid lines are drawn in the hole picture: vertical lines are valence holes, horizontal lines in gray box are holes in core level 1 ($\ket{jm_c}$ in the amplitude and $\ket{jm_c''}$ in the conjugate, with $m_c$ and $m_c''$ summed independently), and lines in the open box are holes $\ket{j'm_c'}$ in core level 2.
Dashed lines are photons; the box at the bottom corresponds to the geometric tensor and the remaining vertices and solid lines to the electronic tensor.
The central part of (c) is regarded as the core analyzer.}
\label{fig:proc}
\end{figure*}

The kind of observable is determined by the states between which the operator $\hat{Q}^{(\mathrm{orb})}_{l_2}\hat{P}_j\hat{Q}^{(\mathrm{orb})}_{l_1}$ in Eq.~(\ref{eq:master}) is sandwiched (Fig.~\ref{fig:proc} and Table~\ref{tab:proc}).

\begin{table*}[tb]
\caption{Comparison of the resonant processes.}
\label{tab:proc}
\begin{ruledtabular}
\begin{tabular}{lp{0.2\textwidth}p{0.3\textwidth}p{0.32\textwidth}}
Process & Final state & Appearance of multipoles & Information\\
\hline
XAS & Valence states (summed) & Intensity linear in $\langle\hat{X}\rangle$ & Expectation values of site multipoles\\
RXS & $\ket{f}=\ket{i}$ & Amplitude linear in $\langle\hat{X}\rangle$ & Expectation values and structure factor\\
RIXS & Valence excited states & Amplitude $\propto\braket{f|\hat{X}|i}$ & Dynamical correlation functions of multipoles\\
RXES & Hole in core level 2 & Intensity linear in $\langle\hat{X}\rangle$ (with core analyzer) & Expectation values of multipoles invisible in XAS\\
\end{tabular}
\end{ruledtabular}
\end{table*}

\subsubsection{XAS}
The imaginary part of the forward elastic scattering amplitude of the same photon ($\ket{f}=\ket{i}$, $\bm{k}'=\bm{k}$, $\bm{\epsilon}'=\bm{\epsilon}$) gives the absorption intensity (optical theorem).
Making this replacement in Eq.~(\ref{eq:KHD}) and using the two approximations, the absorption intensity becomes
\begin{align}
I_{\rm XAS}(\omega)&\propto-\mathrm{Im}\,F_{ii}\bigr|_{\bm{k}'=\bm{k},\ \bm{\epsilon}'=\bm{\epsilon}}
\notag\\
&
=-\mathrm{Im}\sum_{l_1,l_1'}\sum_m
\frac{\braket{i|t^\dagger_{l_1'}(\bm{k},\bm{\epsilon})|m}\braket{m|t_{l_1}(\bm{k},\bm{\epsilon})|i}}{E_i+\hbar\omega-E_m+i\Gamma_m/2}
\notag\\
&
\simeq-\mathrm{Im}\,R_j(\omega)\sum_{l_1,l_1'}\braket{i|t^\dagger_{l_1'}(\bm{k},\bm{\epsilon})\,\hat{P}_j\,t_{l_1}(\bm{k},\bm{\epsilon})|i}.
\label{eq:xas}
\end{align}
Here $l_1'$ is the absorption rank on the complex-conjugate side [left vertex in Fig.~\ref{fig:proc}(a)]; in terms of the forward scattering amplitude, it is the emission rank $l_2$ of Eq.~(\ref{eq:KHD}) reinterpreted for the same photon as the absorption.
The XAS intensity is the square of the first-order absorption amplitude $\braket{m|t|i}$ with $t=\sum_{l_1}t_{l_1}(\bm{k},\bm{\epsilon})$, and its equality to the imaginary part of the forward scattering amplitude follows from
\begin{align}
&
-\mathrm{Im}\,F_{ii}\bigr|_{\bm{k}'=\bm{k},\ \bm{\epsilon}'=\bm{\epsilon}}
\notag\\&\quad
=\sum_m\bigl|\braket{m|t|i}\bigr|^2\frac{\Gamma_m/2}{(E_i+\hbar\omega-E_m)^2+\Gamma_m^2/4}.
\end{align}
In XAS the intermediate states $\ket{m}$ of the KH formula are the final states of absorption, and the right-hand side is Fermi's golden rule with the $\delta$ function replaced by a Lorentzian of width $\Gamma_m$.
Within the approximations, the sum of matrix elements is real, and the imaginary part arises only from $-\mathrm{Im}\,R_j=(\Gamma_j/2)/[(\hbar\omega-E_j)^2+\Gamma_j^2/4]$.
Since the energy dependence is only the Lorentzian of $R_j$, the intensity integrated over the edge gives the expectation values of multipoles in the ground state, which is the basis of the sum rules.

\subsubsection{RXS}
In elastic scattering ($\ket{f}=\ket{i}$) the amplitude itself gives the expectation values of multipoles.
In a crystal the amplitude of each site $\bm{R}_n$ is multiplied by $e^{i(\bm{k}-\bm{k}')\cdot\bm{R}_n}$ and summed, so that antiferroically ordered multipoles, which cancel out over the whole crystal, become visible at forbidden reflections~\cite{Dmitrienko1983,Carra1994,Dmitrienko2005,Nakao2001,Paixao2002}.
In addition, since generally $\bm{k}'\neq\bm{k}$ and $\bm{\epsilon}'\neq\bm{\epsilon}$, more kinds of geometric tensors are available, and in the E1-E2 channel $Q_1$ and $Q_3$, which vanish in XAS, become visible (Sec.~\ref{subsec:PT})~\cite{DiMatteo2005,Dmitrienko2005}.

\subsubsection{RIXS}
If the final state is an excited state of the valence electrons, the amplitude is the transition matrix element of multipoles $\braket{f|\hat{X}|i}$.
The intensity $\sum_f|F_{fi}|^2\delta(\hbar\omega-\hbar\omega'-E_f+E_i)$ corresponds to dynamical correlation functions of multipole operators~\cite{Kotani2001,Ament2011}.

\subsubsection{RXES}
If the hole is filled by an electron of another core level 2 in the emission, a hole in core level 2 remains in the final state, and the amplitude does not take the form of an expectation value of valence multipoles.
If one sums over the states of core level 2 at the level of the intensity, the emission process acts as an ``analyzer'' of the hole distribution in core level 1, and multipoles invisible in XAS and RXS contribute to the intensity (Sec.~\ref{sec:rxes})~\cite{Carra1995,Braicovich2003}.

\section{Representation of the amplitude in the complete multipole basis}\label{sec:geom}
\subsection{Scalar-product form of the amplitude}\label{subsec:mpexp}
Within the two approximations, the amplitude~(\ref{eq:master}) is written as a scalar product of the \textit{geometric tensor} $G$, determined only by the experimental configuration, and the \textit{electronic tensor} $\hat{W}$, determined only by the material (Appendices~\ref{app:scalar} and \ref{app:omega}):
\begin{align}
F_{fi}&
=\delta_{fi}F^{(0)}
-R_j(\omega)\sum_{l_1,l_2}c^*_{l_2}c_{l_1}\sum_{lm}(-1)^m\,G^{(l_2l_1)}_{l,-m}
\notag\\&\hspace{4cm}\times
\braket{f|\hat{W}^{(l_1l_2)}_{lm}(j)|i}.
\label{eq:scalar}
\end{align}
Here $\sum_m(-1)^mA_{l,-m}B_{lm}$ is the rotationally invariant scalar product of two rank-$l$ spherical tensors.
$F^{(0)}$ is a material-independent constant equal to the value for completely empty valence states, which is omitted hereafter.
The overall minus sign arises because the absorption counts with respect to the valence holes.
The geometric tensor $G^{(l_2l_1)}_{lm}=[\bar{g}'^{(l_2)}\otimes g^{(l_1)}]^{(l)}_m$ is the composition of the polarization and wave-vector tensors of the emission ($\bar{g}'$) and absorption ($g$) sides (Sec.~\ref{subsec:geomdef}), and the electronic tensor $\hat{W}^{(l_1l_2)}_{lm}(j)$ is a one-body valence operator obtained by sandwiching the $j$ multiplet of the core between $\hat{Q}^{(\mathrm{orb})}_{l_1m_1}$ and $\hat{Q}^{(\mathrm{orb})}_{l_2m_2}$ contained in the two transition operators and coupling them to rank $l$ [Eq.~(\ref{eq:Wdef})].

\subsection{Electronic tensor and the complete multipole basis}\label{subsec:Wexp}
The electronic tensor $\hat{W}^{(l_1l_2)}_{lm}(j)$ is expanded in the complete multipole basis with spinless ($s=0$) and spinful ($s=1$) components~\cite{Kusunose2020,Hayami2024},
\begin{align}
\hat{X}^{(s)}_{lm}(k)=i^{s+k}\bigl[\hat{X}^{(\mathrm{orb})}_{l+k}\otimes\sigma^{(s)}\bigr]^{(l)}_m,
\quad
(k=-s,\dots,s)
\label{eq:Xdef}
\end{align}
as
\begin{align}
\hat{W}^{(l_1l_2)}_{lm}(j)=\sum_{s,k}\alpha^{(l_1l_2)}_{l,s,k}(j)\,\hat{X}^{(s)}_{lm}(k).
\label{eq:Wexp}
\end{align}
Here $\hat{X}^{(\mathrm{orb})}_{\kappa\xi}$ ($X=Q,M,T,G$; $\kappa=l+k$) are orbital multipole operators connecting the valence shells $L_2$ and $L_1$, and $\sigma^{(s)}$ is the identity ($s=0$) or spin operator ($s=1$: spherical components of the Pauli matrices).
The expansion coefficients are obtained in closed form as
\begin{widetext}
\begin{align}
\alpha^{(l_1l_2)}_{l,s,k}(j)=\frac{(-1)^{L_1+L_2+l_c+j+\frac{1}{2}+l}\,(2j+1)(2\kappa+1)}{i^{s+k}\,\braket{L_1\|\hat{X}^{(\mathrm{orb})}_\kappa\|L_2}}\sqrt{\frac{2s+1}{2}}\,
\braket{L_1\|\hat{Q}^{(\mathrm{orb})}_{l_1}\|l_c}\braket{l_c\|\hat{Q}^{(\mathrm{orb})}_{l_2}\|L_2}
\begin{Bmatrix}l_c&l_c&s\\ \frac{1}{2}&\frac{1}{2}&j\end{Bmatrix}
\begin{Bmatrix}l_1&l_2&l\\ l_c&l_c&s\\ L_1&L_2&\kappa\end{Bmatrix},
\label{eq:alpha}
\end{align}
\end{widetext}
where the reduced matrix elements, which include the radial integrals, are defined by
\begin{align}
\braket{j_1m_1|\hat{X}_{lm}|j_2m_2}=C^{j_1m_1}_{lm,j_2m_2}\frac{\braket{j_1\|\hat{X}_l\|j_2}}{\sqrt{2j_1+1}}.
\end{align}
The coefficient $\alpha$ is a known number determined only by the core level and the ranks $l_1,l_2$, and an observable multipole is determined by a finite $\alpha$ (Sec.~\ref{subsec:PT}) together with the presence of a conjugate geometric tensor as discussed below.

\subsection{Geometric tensors}\label{subsec:geomdef}
Since $c_1=1$ and $c_2=i/\sqrt{6}$, Eq.~(\ref{eq:scalar}) is written for each pair of multipole ranks $(l_1,l_2)$ as
\begin{align}
F_{fi}&
=-R_j(\omega)\sum_{lm}(-1)^m\Bigl[K_{l,-m}\braket{f|\hat{W}^{(11)}_{lm}|i}
\notag\\&\quad
+\frac{1}{6}\,H_{l,-m}\braket{f|\hat{W}^{(22)}_{lm}|i}
\notag\\&\quad\quad
+\frac{1}{\sqrt{3}}\Bigl(S^{(+)}_{l,-m}\braket{f|\hat{W}^{(-)}_{lm}|i}
+i\,S^{(-)}_{l,-m}\braket{f|\hat{W}^{(+)}_{lm}|i}\Bigr)\Bigr].
\label{eq:Fchannel}
\end{align}
The geometric tensors of the channels are given as follows (Appendix~\ref{app:geom}).

\subsubsection{E1-E1}
The tensors of rank $l=0,1,2$ consist only of polarizations:
\begin{align}
&
K_{lm}\equiv G^{(11)}_{lm}=[\bar{\bm{\epsilon}}'\otimes\bm{\epsilon}]^{(l)}_m,
\notag\\
&
K_0=-\frac{1}{\sqrt{3}}\,\bm{\epsilon}'^*\cdot\bm{\epsilon},
\quad
\bm{K}_1=\frac{i}{\sqrt{2}}\,\bm{\epsilon}'^*\times\bm{\epsilon},
\notag\\
&
K_{2,0}=\sqrt{\frac{3}{2}}\,\mathcal{S}_{zz},
\quad
K_{2,\pm1}=\mp\bigl(\mathcal{S}_{zx}\pm i\,\mathcal{S}_{yz}\bigr),
\notag\\
&
K_{2,\pm2}=\frac{1}{2}\bigl(\mathcal{S}_{xx}-\mathcal{S}_{yy}\pm2i\,\mathcal{S}_{xy}\bigr),
\label{eq:K}
\end{align}
where $\mathcal{S}_{ab}=(\epsilon'^*_a\epsilon_b+\epsilon'^*_b\epsilon_a)/2-(1/3)\,(\bm{\epsilon}'^*\cdot\bm{\epsilon})\delta_{ab}$ is the symmetric traceless part of $\epsilon'^*_a\epsilon_b$.
In XAS ($\bm{\epsilon}'=\bm{\epsilon}$), $K_0$ represents the intensity of the incident light, $\bm{K}_1$ the degree of circular polarization (parallel to $\bm{k}$ with opposite signs for left and right circular polarization), and $K_2$ the direction of linear polarization.

\subsubsection{E2-E2}
With the wave-vector tensor $\Lambda_{lm}=[\bm{k}'\otimes\bm{k}]^{(l)}_m$ ($l=0,1,2$),
\begin{align}
H_{lm}&\equiv G^{(22)}_{lm}
=5\sum_{l_\epsilon,l_k=0}^{2}\sqrt{(2l_\epsilon+1)(2l_k+1)}
\begin{Bmatrix}1&1&2\\ 1&1&2\\ l_\epsilon&l_k&l\end{Bmatrix}
\notag\\&\hspace{4cm}\times
\bigl[K_{l_\epsilon}\otimes\Lambda_{l_k}\bigr]^{(l)}_m
\end{align}
($l=0,\dots,4$), which is the composition of the polarization part $K$ and the wave-vector part $\Lambda$.

\subsubsection{E1-E2 and E2-E1}
The tensors $G^{(12)}_{lm}=[\bar{\bm{\epsilon}}'\otimes[\bm{\epsilon}\otimes\bm{k}]^{(2)}]^{(l)}_m$ and $G^{(21)}_{lm}=[[\bar{\bm{\epsilon}}'\otimes\bm{k}']^{(2)}\otimes\bm{\epsilon}]^{(l)}_m$ ($l=1,2,3$) are written as
\begin{align}
&
G^{(12)}_{lm}=\sum_{l_\epsilon}\beta_{ll_\epsilon}\,[K_{l_\epsilon}\otimes\bm{k}]^{(l)}_m,
\notag\\&
G^{(21)}_{lm}=\sum_{l_\epsilon}(-1)^{l_\epsilon+l+1}\beta_{ll_\epsilon}\,[K_{l_\epsilon}\otimes\bm{k}']^{(l)}_m,
\notag\\&\qquad
\beta_{ll_\epsilon}=(-1)^{l+1}\sqrt{5(2l_\epsilon+1)}\begin{Bmatrix}1&1&l_\epsilon\\ 1&l&2\end{Bmatrix}.
\end{align}
Since these two appear as a pair with $c^*_1c_2=-c^*_2c_1$ in the amplitude, we recombine them into the sum and difference
\begin{align}
S^{(\pm)}_{lm}&\equiv\frac{1}{2}\bigl(G^{(12)}_{lm}\pm G^{(21)}_{lm}\bigr)
\notag\\
&=\frac{1}{2}\sum_{l_\epsilon}^{l_\epsilon+l=\text{odd}}\beta_{ll_\epsilon}[K_{l_\epsilon}\otimes\bm{k}^{\pm}]^{(l)}_m
\notag\\&\qquad
+\frac{1}{2}\sum_{l_\epsilon}^{l_\epsilon+l=\text{even}}\beta_{ll_\epsilon}[K_{l_\epsilon}\otimes\bm{k}^{\mp}]^{(l)}_m,
\end{align}
with $\bm{k}^\pm=\bm{k}\pm\bm{k}'$.
Similarly, for the electronic tensors we introduce
\begin{align}
\hat{W}^{(+)}_{lm}&=\frac{1}{\sqrt{2}}\bigl(\hat{W}^{(12)}_{lm}+\hat{W}^{(21)}_{lm}\bigr),
\notag\\
\hat{W}^{(-)}_{lm}&=\frac{1}{\sqrt{2}\,i}\bigl(\hat{W}^{(12)}_{lm}-\hat{W}^{(21)}_{lm}\bigr),
\end{align}
both of which are Hermitian spherical tensor operators because $(\hat{W}^{(l_1l_2)}_{lm})^\dagger=(-1)^m\hat{W}^{(l_2l_1)}_{l,-m}$.
Note that $S^{(+)}$ couples to $\hat{W}^{(-)}$ and $S^{(-)}$ to $\hat{W}^{(+)}$.
In XAS ($\bm{k}^-=0$, $\bm{k}^+=2\bm{k}$), only the terms with odd $l_\epsilon+l$ survive in $S^{(+)}_l$, while only those with even $l_\epsilon+l$ in $S^{(-)}_l$.

\subsection{Inversion and time-reversal symmetries and observable multipoles}\label{subsec:PT}
A symmetry operation on the sample is equivalent to the inverse transformation of the probe~\cite{Goulon2003}.
The spatial inversion $P$ of the sample corresponds to $(\bm{\epsilon},\bm{k})\to(-\bm{\epsilon},-\bm{k})$, and the time reversal $\mathcal{T}$ to $(\bm{\epsilon},\bm{k})\to(\bm{\epsilon}^*,-\bm{k})$.
Since the amplitude is a scalar product, \textit{the $(P,\mathcal{T})$ parities of a geometric tensor determine those of the electronic multipoles to couple with}.
$K$ is quadratic in $\bm{\epsilon}$ and hence $P$ even; $K_0$ and $K_2$ are $\mathcal{T}$ even and $\bm{K}_1\propto\bm{\epsilon}^*\times\bm{\epsilon}$ is $\mathcal{T}$ odd.
Since $\bm{k}$ is $P$ odd and $\mathcal{T}$ odd, $\Lambda$ is $P$ even and $\mathcal{T}$ even, while $S^{(\pm)}$ are $P$ odd with $\mathcal{T}$ parity determined by the product with the $K$ part as discussed below (Table~\ref{tab:geomPT}).

\begin{table*}[tb]
\caption{$(P,\mathcal{T})$ parities of the geometric tensors and the multipoles to couple with.}
\label{tab:geomPT}
\begin{ruledtabular}
\begin{tabular}{lcccl}
Geometric tensor & $P$ & $\mathcal{T}$ & Coupled multipoles & Origin\\
\hline
$K_0,\ K_2$ & $+$ & $+$ & $Q_0,\ Q_2$ & Intensity and direction of linear polarization\\
$\bm{K}_1$ & $+$ & $-$ & $M_1$ & Circular polarization (XMCD)\\
$H_{0,2,4}$ / $H_{1,3}$ & $+$ & $+$ / $-$ & $Q_{0,2,4}$ / $M_{1,3}$ & E2 transition\\
$S^{(+)}_{1,3}\sim[K_{0,2}\otimes\bm{k}^+]$ & $-$ & $-$ & $T_1,\ T_3$ & $\mathcal{T}$ even $\times$ $\mathcal{T}$ odd\\
$S^{(+)}_2\sim[\bm{K}_1\otimes\bm{k}^+]$ & $-$ & $+$ & $G_2$ & $\mathcal{T}$ odd $\times$ $\mathcal{T}$ odd (XNCD)\\
$S^{(-)}_2\sim[K_2\otimes\bm{k}^+]$ & $-$ & $-$ & $M_2$ & Nonreciprocal XMLD\\
$S^{(-)}_{1,3}$ (RXS only) & $-$ & $+$ & $Q_1,\ Q_3$ & See main text\\
\end{tabular}
\end{ruledtabular}
\end{table*}

\subsubsection{Difference between XAS and RXS}
$S^{(-)}_{1,3}$ consists of a term proportional to $\bm{K}_1\times\bm{k}^+$ and a term proportional to $\bm{k}^-$.
In XAS, $\bm{k}^-=0$, and $\bm{K}_1\parallel\bm{k}^+$ because $\bm{\epsilon}\perp\bm{k}$, so both terms vanish.
Therefore the electric dipole $Q_1$ and the electric octupole $Q_3$ are invisible in XAS in principle, and become visible in RXS with $\bm{k}'\neq\bm{k}$~\cite{DiMatteo2005,Dmitrienko2005}.
Note that in RXS with $\bm{k}'\neq\bm{k}$, time reversal interchanges the incident and scattered waves (reciprocity: the process $(\bm{k},\bm{\epsilon})\to(\bm{k}',\bm{\epsilon}')$ is mapped to $(-\bm{k}',\bm{\epsilon}'^*)\to(-\bm{k},\bm{\epsilon}^*)$).
Hence $\bm{k}^+=\bm{k}+\bm{k}'$ is $\mathcal{T}$ odd, whereas $\bm{k}^-=\bm{k}-\bm{k}'$ does not change sign and is $\mathcal{T}$ even.
Consequently, both terms of $S^{(-)}_{1,3}$, namely $\bm{K}_1\times\bm{k}^+$ and $[K_{0,2}\otimes\bm{k}^-]$, are $\mathcal{T}$ even and couple to $Q_1$ and $Q_3$ (Table~\ref{tab:geomPT}).

\subsubsection{Parity and types of multipoles}
Since the reduced matrix elements $\braket{L_1\|\hat{Q}^{(\mathrm{orb})}_{l_1}\|l_c}$ and $\braket{l_c\|\hat{Q}^{(\mathrm{orb})}_{l_2}\|L_2}$ are nonzero only when $L_1+l_1+l_c$ and $L_2+l_2+l_c$ are even, the parity of $\hat{X}^{(s)}_{lm}(k)$ is $(-1)^{L_1+L_2}=(-1)^{l_1+l_2}$.
Thus E1-E1 and E2-E2 couple to even-parity multipoles and E1-E2 to odd-parity ones.
The type of multipole is determined by the factor $i^{s+k}\braket{L_1\|\hat{X}^{(\mathrm{orb})}_\kappa\|L_2}$ in Eq.~(\ref{eq:alpha}).
The reduced matrix elements of $\hat{X}^{(\mathrm{orb})}_\kappa$ are real for $X=Q,M$ and purely imaginary for $X=T,G$. For $l_1=l_2$ the other factors in $\alpha$ are real, so that $\hat{X}^{(s)}_{lm}(k)$ is $Q$ or $M$ for even $s+k$ and $T$ or $G$ for odd $s+k$ (for a single shell, $Q$ or $T$ for even $l$, and $M$ or $G$ for odd $l$).
Moreover, for $l_1=l_2$ and a single shell, the coefficients with odd $s+k$ vanish owing to the symmetry of the $9j$ symbol (Appendix~\ref{app:omega}).
Therefore only $Q$ and $M$ are visible in E1-E1 and E2-E2, and the E1-E2 channel or RXES (Sec.~\ref{sec:rxes}) is needed to observe $T$ and $G$.
In E1-E2, $Q$ (odd $l$) or $M$ (even $l$) appears in $\hat{W}^{(+)}$, and $T$ (odd $l$) or $G$ (even $l$) in $\hat{W}^{(-)}$, in agreement with Table~\ref{tab:geomPT}.
As an example, Table~\ref{tab:pd} lists the multipoles appearing in E1-E1 at the $L_{2,3}$ edges ($p\to d$). The quantities in the XMCD and XMLD sum rules~\cite{Thole1992,Carra1993,vanderLaan1998a,Yamasaki2025} are all $Q$ and $M$ with $l\le2$ in this table.

\begin{table}[tb]
\caption{Visible multipoles in the E1-E1 channel at the $L_{2,3}$ edges ($p\to d$). $X_l=X_l^{(0)}(0)=X_l^{\rm (orb)}$.}
\label{tab:pd}
\begin{ruledtabular}
\begin{tabular}{cccll}
$l$ & $(\kappa,s)$ & $k$ & Multipole & Meaning\\
\hline
0 & $(0,0)$ & $0$ & $Q_0$ & Number of holes\\
  & $(1,1)$ & $+1$ & $Q^{(1)}_0(+1)$ & $\bm{l}\cdot\bm{\sigma}$\\
1 & $(1,0)$ & $0$ & $M_1$ & Orbital magnetic moment\\
  & $(0,1)$ & $-1$ & $M^{(1)}_1(-1)$ & Spin magnetic moment\\
  & $(2,1)$ & $+1$ & $M^{(1)}_1(+1)$ & Anisotropic spin density ($T_z$ term)\\
2 & $(2,0)$ & $0$ & $Q_2$ & Electric quadrupole\\
  & $(1,1)$ & $-1$ & $Q^{(1)}_2(-1)$ & Spin-orbital electric quadrupole\\
  & $(3,1)$ & $+1$ & $Q^{(1)}_2(+1)$ & Spin-orbital electric quadrupole\\
\end{tabular}
\end{ruledtabular}
\end{table}

\subsubsection{Separation of spinless and spinful components}
The spin rank takes only $s=0,1$; the ``1'' part of $\hat{P}_j$ [Eq.~(\ref{eq:Ppm})] extracts spinless ($s=0$) multipoles and the $\bm{l}\cdot\bm{\sigma}$ part spinful ($s=1$) ones.
The $j$ dependence of $\alpha$ resides only in $(2j+1)$ and the $6j$ symbol, so that
\begin{align}
\frac{\alpha_{l,0,0}(j_-)}{\alpha_{l,0,0}(j_+)}=\frac{l_c}{l_c+1},\qquad
\frac{\alpha_{l,1,k}(j_-)}{\alpha_{l,1,k}(j_+)}=-1,
\end{align}
which is equivalent to $1=\hat{P}_{j_+}+\hat{P}_{j_-}$ and $\bm{l}\cdot\bm{\sigma}=l_c\hat{P}_{j_+}-(l_c+1)\hat{P}_{j_-}$~\cite{Yamasaki2025}.
Hence, from the intensities $I^\pm$ integrated over the $j_\pm$ edges, the combinations
\begin{align}
I^{(0)}&\equiv\frac{l_c+1}{2l_c+1}\bigl(I^++I^-\bigr),
\notag\\
I^{(1)}&\equiv\frac{l_c}{2l_c+1}I^+-\frac{l_c+1}{2l_c+1}I^-
\end{align}
contain only spinless and only spinful contributions, respectively.
The same holds in the E1-E2 channel, and spinless and spinful sum rules are obtained for all four types $Q$, $M$, $T$, and $G$.

\subsubsection{XAS sum rules}
Substituting Eqs.~(\ref{eq:scalar}) and (\ref{eq:Wexp}) into the XAS intensity~(\ref{eq:xas}) and integrating over the $j$ edge, where the integral of $-\mathrm{Im}\,R_j$ gives $\pi$, we obtain
\begin{align}
&
\sum_{l_1,l_1'}c^*_{l_1'}c_{l_1}\sum_{lm}(-1)^m\,G^{(l_1'l_1)}_{l,-m}\sum_{s,k}\alpha^{(l_1l_1')}_{l,s,k}(j)\,\braket{\hat{X}^{(s)}_{lm}(k)}
\notag\\&\hspace{4cm}
=-\frac{1}{\pi}\int_{j}I_{\rm XAS}\,d\omega,
\label{eq:sumrule}
\end{align}
where $G^{(l_1'l_1)}$ is the geometric tensor with $\bm{k}'=\bm{k}$, $\bm{\epsilon}'=\bm{\epsilon}$, and $\braket{\cdots}$ is the expectation value in the initial state.
Replacing the integrated intensity on the right-hand side by $I^{(0)}$ or $I^{(1)}$ and $\alpha(j)$ on the left-hand side by $\alpha(j_+)$ restricts the sum over $s$ to $s=0$ or $s=1$, which gives the sum rules for the expectation values of spinless and spinful multipoles.
The geometric tensors and multipoles coupled in each channel are: in E1-E1, $K_{0,2}$ with $Q$ ($l=0,2$) and $\bm{K}_1$ with $M$ ($l=1$); in E2-E2, $H_{0,2,4}$ with $Q$ and $H_{1,3}$ with $M$; in E1-E2, $S^{(+)}_{1,3}$ with $T$, $S^{(+)}_2$ with $G$, and $S^{(-)}_2$ with $M$.
Solving the set of $I^{(0)}$ and $I^{(1)}$ measured for various polarizations and incident directions as simultaneous equations yields the expectation values of multipoles.
For example, at the $L_{2,3}$ edges in E1-E1, $Q_0$, $M_z$, and $Q_{3z^2-r^2}$ are obtained from left and right circular polarizations and linear polarization along $z$, and $Q_{x^2-y^2}$ from the difference between linear polarizations along $x$ and $y$. These include the orbital and spin sum rules~\cite{Thole1992,Carra1993,vanderLaan1998a,vanderLaan1998b}.
The integrated RXES intensity gives sum rules of the same form, to which the expectation values of multipoles invisible in XAS are added (Sec.~\ref{sec:rxes})~\cite{Carra1995,Braicovich2003,Borgatti2004,Mizumaki2026}.

\subsubsection{RIXS and multipole correlation functions}
When the final state is an excited state of the valence electrons, combining the indices into $\gamma\equiv(l,m,s,k)$ and writing $\hat{X}_\gamma\equiv\hat{X}^{(s)}_{lm}(k)$, the amplitude~(\ref{eq:scalar}) becomes a linear combination of transition matrix elements of multipoles,
\begin{align}
&F_{fi}=-R_j(\omega)\sum_{\gamma}A_\gamma\,\braket{f|\hat{X}_\gamma|i},
\notag\\
&A_\gamma=\sum_{l_1,l_2}c^*_{l_2}c_{l_1}(-1)^mG^{(l_2l_1)}_{l,-m}\,\alpha^{(l_1l_2)}_{l,s,k}(j),
\end{align}
where the coefficients $A_\gamma$ are determined by the experimental configuration.
Fixing the energy loss $\hbar\Delta\omega=\hbar\omega-\hbar\omega'$ and summing over final states, the intensity is
\begin{align}
&I_{\rm RIXS}(\Delta\omega)=|R_j(\omega)|^2\sum_{\gamma,\gamma'}A^*_{\gamma'}A_\gamma\,S_{\gamma'\gamma}(\Delta\omega),
\notag\\
&S_{\gamma'\gamma}(\Delta\omega)=\sum_f\braket{i|\hat{X}^\dagger_{\gamma'}|f}\braket{f|\hat{X}_\gamma|i}\,\delta(E_f-E_i-\hbar\Delta\omega).
\end{align}
$S_{\gamma'\gamma}(\Delta\omega)$ is the dynamical correlation (spectral) function of multipoles, and the choice of geometric tensors determines which multipole excitations---spin and orbital excitations, fluctuations of toroidal multipoles, and so on---are observed~\cite{Ament2011}.
In a crystal, the amplitude of each site acquires the phase $e^{i(\bm{k}-\bm{k}')\cdot\bm{R}_n}$, so that $S_{\gamma'\gamma}(\Delta\omega)$ becomes the dynamical structure factor of multipoles depending on the momentum transfer $\bm{k}-\bm{k}'$.
The summation indices $l_1,l_2$ in $A^*_{\gamma'}$ correspond to $l_1',l_2'$ on the complex-conjugate side in Fig.~\ref{fig:proc}(b).
Integration over $\Delta\omega$ gives the static correlation $\braket{i|\hat{X}^\dagger_{\gamma'}\hat{X}_\gamma|i}$, and the $f=i$ term coincides with elastic scattering (RXS).

\section{Recoupling formula for RXES}\label{sec:rxes}
\subsection{RXES process}
We consider the process in which, after the absorption creates a hole $\ket{jm_c}$ in core level 1 (orbital angular momentum $l_c$), an electron of another core level 2 ($l_c'$) fills it with the emission of a photon $(\bm{k}',\bm{\epsilon}')$, leaving a hole $\ket{j'm_c'}$ in core level 2 in the final state; an example is the $3d_{5/2}\to2p_{3/2}$ emission (L$\alpha_1$ line) after $L_3$ absorption~\cite{Krisch1995,Fukui2001}.
As in Sec.~\ref{sec:start}, the ranks of absorption and emission are denoted by $l_1$ and $l_2$.
In a core-to-core transition only one of E1 and E2 is allowed depending on the parity of $l_c+l_c'$, so that \textit{the emission rank $l_2$ is unique} and there is no interference term on the emission side.
On the other hand, both E1 and E2 can contribute to the absorption.

Summing over $m_c'$ in the final state and over the valence states $f$, and integrating over the emission energy, the intensity follows from the first line of Eq.~(\ref{eq:master}) as
\begin{align}
&
I_{\rm RXES}(\bm{\epsilon}')=|R_j(\omega)|^2\sum_{f}\sum_{m_c'}
\notag\\&\times
\Bigl|\sum_{l_1}\sum_{m_c}
\braket{f;j'm_c'|t^\dagger_{l_2}(\bm{k}',\bm{\epsilon}')|jm_c}
\braket{jm_c|t_{l_1}(\bm{k},\bm{\epsilon})|i}\Bigr|^2.
\label{eq:rxesI}
\end{align}
Here $\ket{f;j'm_c'}$ is the final state with a hole $\ket{j'm_c'}$ in core level 2 and the valence electrons in state $f$, and $\ket{jm_c}$ represents the intermediate state with a hole in core level 1 (in the fast-collision approximation).
We consider only this energy-integrated intensity, because the integration makes the sum over $f$ complete, so that the intensity becomes an expectation value in the initial state and can be expanded in multipoles in the same way as XAS; the emission-energy-resolved spectrum contains additional information on the final-state multiplets, which is beyond the scope of this paper.
We fix the emitted polarization $\bm{\epsilon}'$ here and discuss the treatment of polarization (unresolved, helicity-resolved, or linear-polarization-resolved) in Sec.~\ref{subsec:emgeom}.

\subsection{Recoupling formula}
We rewrite Eq.~(\ref{eq:rxesI}) in three steps (details in Appendix~\ref{app:rxes}).

\subsubsection{Sum over final states}
Expanding $|\cdots|^2$ and summing over $f$ and $m_c'$, $\sum_{m_c'}\ket{j'm_c'}\bra{j'm_c'}$ becomes the projector $\hat{P}_{j'}$ onto the $j'$ multiplet of core level 2 ($l_c'$).
The intensity then reads
\begin{align}
I_{\rm RXES}(\bm{\epsilon}')&=|R_j(\omega)|^2\sum_{l_1,l_1'}\braket{i|t^\dagger_{l_1'}(\bm{k},\bm{\epsilon})\,\hat{A}\,t_{l_1}(\bm{k},\bm{\epsilon})|i},
\label{eq:rxesA}
\end{align}
with
\begin{align}
\hat{A}&\equiv\hat{P}_j\hat{M}\hat{P}_j,
\quad
\hat{M}=t^\dagger_{l_2}(\bm{k}',\bm{\epsilon}')\,\hat{P}_{j'}\,t_{l_2}(\bm{k}',\bm{\epsilon}'),
\label{eq:Adef}
\end{align}
where $l_1$ and $l_1'$ are the absorption ranks in the amplitude and its complex conjugate [right and left vertices in Fig.~\ref{fig:proc}(c)].
In the following, an RXES channel is labeled as $l_1$--$l_1'(l_2)$, i.e., by the multipoles of the absorption in the amplitude and in its complex conjugate, followed by the common emission multipole in parentheses. For example, E1--E2(E1) denotes $l_1=1$, $l_1'=2$, $l_2=1$, i.e., the term with E1--E2 absorption in the amplitude and its complex conjugate, and E1 emission.
The counterparts of E1-E1, E2-E2, and E1-E2 in XAS are E1--E1(E1), E2--E2(E1), and E1--E2(E1) (and E2--E1(E1)).
Compared with Eq.~(\ref{eq:xas}) for XAS, the core projector $\hat{P}_j$ is replaced by the operator $\hat{A}$ acting within core level 1, and $-\mathrm{Im}\,R_j$ by $|R_j|^2$.
$\hat{M}$ represents the process in which the hole in core level 1 is filled by an electron of core level 2 and returns.
$\hat{A}$ weights the states of the hole in core level 1 by the observation of the emission, and we call it the \textit{core analyzer}.
When the core is eliminated and the result is written in terms of valence operators, a minus sign and a state-independent constant appear as in Sec.~\ref{sec:geom}.

\subsubsection{Multipole expansion of the core analyzer}
Since $\hat{A}$ is an operator within the $j$ multiplet, it is expanded in the unit tensors of the $j$ multiplet, $\braket{jm'|\hat{U}^{(l)}_{m}|jm}\equiv C^{jm'}_{lm,jm}$ ($\hat{U}^{(0)}=\hat{P}_j$), as
\begin{align}
\hat{A}=|c_{l_2}|^2\sum_{l_Am_A}(-1)^{l_A+m_A}\,G'_{l_A,-m_A}\,e_{l_A}(j,j')\,\hat{U}^{(l_A)}_{m_A}.
\label{eq:analyzer}
\end{align}
Here $G'_{lm}=[\bar{g}'^{(l_2)}\otimes g'^{(l_2)}]^{(l)}_{m}$ is the \textit{emission geometric tensor}, determined only by the emitted light (Sec.~\ref{subsec:emgeom}), and
\begin{align}
e_{l_A}(j,j')&=(-1)^{2j}\sqrt{\frac{2l_A+1}{2j+1}}
\begin{Bmatrix}l_2&l_2&l_A\\ j&j&j'\end{Bmatrix}
\notag\\&\hspace{1cm}\times
\braket{j\|\hat{Q}^{(\mathrm{orb})}_{l_2}\|j'}\braket{j'\|\hat{Q}^{(\mathrm{orb})}_{l_2}\|j},
\end{align}
is a known number determined only by the core levels, with $l_A\le2\min(l_2,j)$.
Observing the emission thus amounts to measuring the rank-$l_A$ anisotropy of the $m_c$ distribution of the hole in core level 1.
The $l_A=1$ anisotropy is called \textit{orientation}: when the occupations of $+m_c$ and $-m_c$ differ, the hole carries a net angular momentum $\langle\hat{\bm{j}}\rangle$, and it behaves like a directed arrow ($\mathcal{T}$ odd).
The $l_A=2$ anisotropy is called \textit{alignment}: when the occupations of $\pm m_c$ are equal but depend on $|m_c|$, the hole has a quadrupolar anisotropy such as $\langle3\hat{j}_z^2-\hat{\bm{j}}^2\rangle$, and it behaves like an undirected axis ($\mathcal{T}$ even).

\subsubsection{Composition of absorption and emission geometries}
Recombining the absorption side into rank $l_X$ as in Sec.~\ref{sec:geom} and coupling the absorption rank $l_X$ and the core analyzer rank $l_A$ to the total rank $l$, we obtain
\begin{align}
&
I_{\rm RXES}=-|R_j(\omega)|^2|c_{l_2}|^2\sum_{l_1,l_1'}c^*_{l_1'}c_{l_1}\sum_{l_X,l_A}\sum_{lm}
(-1)^{l_X+l+m}
\notag\\&\hspace{1.5cm}\times
e_{l_A}(j,j')
\mathcal{G}^{(l_X,l_A)}_{l,-m}\braket{i|\hat{\mathcal{W}}^{(l_1l_1')}_{lm}(l_X,l_A)|i},
\label{eq:rxes}
\end{align}
which is the \textit{RXES recoupling formula} (a state-independent constant has been omitted).
The \textit{composite geometric tensor} is $\mathcal{G}^{(l_X,l_A)}_{lm}=[G_{l_X}\otimes G'_{l_A}]^{(l)}_m$, where $G_{l_Xm_X}=[\bar{g}^{(l_1')}\otimes g^{(l_1)}]^{(l_X)}_{m_X}$ is the absorption geometric tensor of the incident light alone (Sec.~\ref{sec:geom} with $\bm{k}'=\bm{k}$, $\bm{\epsilon}'=\bm{\epsilon}$).
The \textit{electronic tensor},
\begin{align}
&
\hat{\mathcal{W}}^{(l_1l_1')}_{lm}(l_X,l_A)=\sum C^{lm}_{l_Xm_X,l_Am_A}C^{l_Xm_X}_{l_1q,l_1'q'}
\notag\\&\hspace{3.5cm}\times
\hat{Q}^{(\mathrm{orb})}_{l_1q}\,\hat{U}^{(l_A)}_{m_A}\,\hat{Q}^{(\mathrm{orb})}_{l_1'q'},
\end{align}
a one-body valence operator, is obtained from the XAS electronic tensor by replacing the central $\hat{P}_j$ with $\hat{U}^{(l_A)}_{m_A}$.
Equation~(\ref{eq:rxes}) has a scalar-product form similar to that for XAS; the only differences are that the geometric tensor is a composition of absorption and emission, and that the electronic tensor contains the core anisotropy $\hat{U}^{(l_A)}$.
Expanding again the electronic tensor $\hat{\mathcal{W}}^{(l_1l_1')}_{lm}(l_X,l_A)$ in the complete multipole basis $\hat{X}^{(s)}_{lm}(k)$ gives
\begin{align}
\hat{\mathcal{W}}^{(l_1l_1')}_{lm}(l_X,l_A)=\sum_{s,k}\alpha^{(l_X,l_A)}_{l,s,k}(j)\,\hat{X}^{(s)}_{lm}(k),
\end{align}
with
\begin{widetext}
\begin{align}
&
\alpha^{(l_X,l_A)}_{l,s,k}(j)=\frac{(-1)^{L_1+L_2+l_X+\kappa+l}\,(2j+1)^{3/2}(2\kappa+1)}{i^{s+k}\,\braket{L_1\|\hat{X}^{(\mathrm{orb})}_\kappa\|L_2}}\sqrt{\frac{(2l_X+1)(2s+1)}{2}}\,
\braket{L_1\|\hat{Q}^{(\mathrm{orb})}_{l_1}\|l_c}\braket{l_c\|\hat{Q}^{(\mathrm{orb})}_{l_1'}\|L_2}
\notag\\&\hspace{7cm}\times
\sum_x(2x+1)
\begin{Bmatrix}l_c&l_c&x\\ \frac{1}{2}&\frac{1}{2}&s\\ j&j&l_A\end{Bmatrix}
\begin{Bmatrix}l_1&l_1'&l_X\\ l_c&l_c&x\\ L_1&L_2&\kappa\end{Bmatrix}
\begin{Bmatrix}l_X&x&\kappa\\ s&l&l_A\end{Bmatrix},
\label{eq:omegaar}
\end{align}
\end{widetext}
(see Appendix~\ref{app:rxes} for the derivation).
The first $9j$ symbol decomposes $\hat{U}^{(l_A)}$ into the core orbital rank $x$ and spin rank $s$, the second transfers the orbital part to the valence shell by the absorption operators, and the $6j$ symbol recouples $(l_X,l_A)\to l$ into $(\kappa,s)\to l$.
For $l_A=0$, Eq.~(\ref{eq:omegaar}) reduces to Eq.~(\ref{eq:alpha}), and apart from the energy factor the intensity equals the XAS intensity multiplied by the emission branching ratio $|c_{l_2}|^2G'_0e_0$.

\subsection{Emission geometric tensor}\label{subsec:emgeom}
The emission geometric tensor $G'_{l_Am_A}=[\bar{g}'^{(l_2)}\otimes g'^{(l_2)}]^{(l_A)}_{m_A}$ has the same form as the absorption tensor $G_{l_Xm_X}$ constructed with the emitted light $(\bm{k}',\bm{\epsilon}')$, and its rank is $l_A=0,\dots,2l_2$.
For E1 emission, $G'_{l_Am_A}=[\bar{\bm{\epsilon}}'\otimes\bm{\epsilon}']^{(l_A)}_{m_A}$, i.e., $K_{l_Am_A}$ of Eq.~(\ref{eq:K}) with both polarizations replaced by that of the emitted light $\bm{\epsilon}'$:
$l_A=0$ is the total emission intensity;
$l_A=1$, $\bm{G}'_1=(i/\sqrt{2})\,\bm{\epsilon}'^*\times\bm{\epsilon}'$, is the helicity of the emitted light ($\mathcal{T}$ odd) and couples to the orientation of the core hole;
$l_A=2$ is the symmetric traceless part of $\epsilon'^*_a\epsilon'_b$ ($\mathcal{T}$ even) and couples to the alignment of the core hole.
For E2 emission, which occurs when $l_c+l_c'$ is even, $G'_{l_A}$ depends on both $\bm{\epsilon}'$ and $\bm{k}'$ and has rank up to $l_A=4$, allowing access to core-hole anisotropies beyond the alignment ($l_A\le3$ for $j=3/2$ and $l_A\le4$ for $j=5/2$).
Because E2 emission is weaker than E1 emission by a factor of order $(kr_c)^2$, and the strong E1 lines from the same core hole dominate the spectrum, we restrict the explicit discussion below to E1 emission; the general formulas above apply to E2 emission without change.
Since the intensity is linear in $G'$, $G'$ is chosen according to the treatment of the emitted polarization as follows.

\subsubsection{Polarization unresolved}
$G'$ is summed over two orthogonal polarizations perpendicular to the emission direction $\hat{\bm{k}}'=\bm{k}'/|\bm{k}'|$.
From $\sum\epsilon'^*_a\epsilon'_b=\delta_{ab}-\hat{k}_a'\hat{k}_b'$,
\begin{align}
G'_0=-\frac{2}{\sqrt{3}},\qquad\bm{G}'_1=0,
\quad
G'_{2m}=-[\hat{\bm{k}}'\otimes\hat{\bm{k}}']^{(2)}_m.
\end{align}

\subsubsection{Helicity resolved}
Taking only one of $\bm{\epsilon}'=(\bm{e}_\theta'\pm i\bm{e}_\phi')/\sqrt{2}$ ($\bm{e}_\theta'\times\bm{e}_\phi'=\hat{\bm{k}}'$),
\begin{align}
G'_0=-\frac{1}{\sqrt{3}},
\quad
\bm{G}'_1=\mp\frac{\hat{\bm{k}}'}{\sqrt{2}},
\quad
G'_{2m}=-\frac{1}{2}[\hat{\bm{k}}'\otimes\hat{\bm{k}}']^{(2)}_m.
\end{align}
The difference between the two helicities retains only the core analyzer rank $l_A=1$.

\subsubsection{Linear polarization resolved}
Taking $\bm{\epsilon}'=\bm{e}_\theta'\cos\chi+\bm{e}_\phi'\sin\chi$ (a real vector),
\begin{align}
&
G'_0=-\frac{1}{\sqrt{3}},
\quad
\bm{G}'_1=0,
\notag\\&
G'_{2m}=-\frac{1}{2}[\hat{\bm{k}}'\otimes\hat{\bm{k}}']^{(2)}_m
\notag\\&\quad
+\frac{\cos2\chi}{2}\Bigl([\bm{e}_\theta'\otimes\bm{e}_\theta']^{(2)}_m-[\bm{e}_\phi'\otimes\bm{e}_\phi']^{(2)}_m\Bigr)
\notag\\&\quad\quad
+\frac{\sin2\chi}{2}\Bigl([\bm{e}_\theta'\otimes\bm{e}_\phi']^{(2)}_m+[\bm{e}_\phi'\otimes\bm{e}_\theta']^{(2)}_m\Bigr).
\end{align}
The difference between two orthogonal linear polarizations ($\chi$ and $\chi+\pi/2$) retains only the second and third terms.

\subsubsection{Polarization analysis and the core analyzer rank $l_A$}
Expressing the polarization state of the emitted light by the Stokes parameters (total intensity $S_0$, linear polarization $S_1$, $S_2$, and circular polarization $S_3$), the correspondence with $l_A$ is as follows.
The \textit{orientation} ($l_A=1$, $\mathcal{T}$ odd) appears only in the circular component $S_3$ and is extracted only by helicity analysis (difference between the two helicities).
The \textit{alignment} ($l_A=2$, $\mathcal{T}$ even) splits into two parts.
The part $-[\hat{\bm{k}}'\otimes\hat{\bm{k}}']^{(2)}$ determined only by the emission direction (the $m_A=0$ component with respect to the $\hat{\bm{k}}'$ axis) rides on the total intensity $S_0$ and is visible without polarization analysis as the angular distribution of the emission.
The part in the plane perpendicular to $\hat{\bm{k}}'$ (the $m_A=\pm2$ components with respect to $\hat{\bm{k}}'$) rides on the linear components $S_1$, $S_2$ and is extracted by linear polarization analysis.
The $m_A=\pm1$ components with respect to $\hat{\bm{k}}'$ are invisible from a single emission direction, and the emission direction must be varied.
\textit{Even without resolving the emitted polarization, the $l_A=2$ component remains if the emission direction is fixed}~\cite{Fukui2001,Braicovich2002,Borgatti2004}; only $l_A=0$ remains when the emission is integrated over the full solid angle.

\subsection{New selection rules}\label{subsec:newrules}
The two $9j$ symbols in Eq.~(\ref{eq:omegaar}) obey parity rules due to their symmetry under column interchange:
\begin{description}
\item[Rule I] (Decomposition of the core.) The first $9j$ symbol is nonzero only if $x+s+l_A$ is even.
\item[Rule II] (Same absorption rank $l_1=l_1'$ and a single shell $L_1=L_2$.) The second $9j$ symbol is nonzero only if $l_X+x+\kappa$ is even.
\end{description}
In XAS ($l_A=0$), Rule I forces $x=s$, and together with Rule II, multipoles with odd $k+s$ ($T$ and $G$) are forbidden (Sec.~\ref{subsec:PT}).
For $l_A=1,2$ in RXES, $x$ and $s$ can be chosen independently, so that the parity of Rule II is satisfied by other combinations, and multipoles forbidden in XAS acquire nonzero coefficients.
Moreover, since the probe rank extends to $l_X\otimes l_A$, even E1 absorption ($l_X\le2$) reaches $l=4$ for $l_A=2$.
Table~\ref{tab:chain} lists the pairs $(l_X,l_A)$ for which each multipole acquires a nonzero coefficient for E1 absorption and E1 emission at the $L_3$ edge (E1--E1(E1)), enumerated numerically.
We take this case as a representative because $j=3/2$ is the smallest $j$ that allows the alignment ($l_A=2$), and the $3d_{5/2}\to2p_{3/2}$ (L$\alpha_1$) emission is a strong line used in practice~\cite{Krisch1995,Fukui2001}; other edges and channels can be evaluated from Eq.~(\ref{eq:omegaar}) in the same way.

\begin{table*}[tb]
\caption{Pairs $(l_X,l_A)$ for which each multipole acquires a nonzero coefficient at the $L_3$ edge ($p\to d$, $j=3/2$) with E1 absorption and E1 emission (E1--E1(E1)).
$l_X$ is the absorption geometric rank (0 and 2: intensity and linear polarization; 1: circular dichroism), and $l_A$ is the core analyzer rank (0 and 2: polarization unresolved; 1: helicity analysis).
The lower part lists the components invisible in XAS and RXS.}
\label{tab:chain}
\begin{ruledtabular}
\begin{tabular}{llll}
Multipole & $(\kappa,s,l)$ & $(l_X,l_A)$ & Remarks\\
\hline
$Q_0$, $Q^{(1)}_0(+1)$ & $(0,0,0)$, $(1,1,0)$ & $(0,0)$, $(1,1)$, $(2,2)$ & \\
$M_1$, $M^{(1)}_1(\mp1)$ & $(1,0,1)$, $(0,1,1)$, $(2,1,1)$ & $(1,0)$, $(0,1)$, $(2,1)$, $(1,2)$ & $(0,1)$: unpolarized absorption and helicity analysis\\
$Q_2$, $Q^{(1)}_2(-1)$ & $(2,0,2)$, $(1,1,2)$ & $(2,0)$, $(1,1)$, $(0,2)$, $(2,2)$ & $(0,2)$: angular distribution of the emission\\
$Q^{(1)}_2(+1)$ & $(3,1,2)$ & $(2,0)$, $(1,1)$, $(2,2)$ & \\
\hline
$G^{(1)}_1(0)$ & $(1,1,1)$ & $(1,1)$, $(2,2)$ & $\mathcal{T}$ even: $K_2\otimes G'_2$ or $\bm{K}_1\otimes\bm{G}'_1$\\
$T^{(1)}_2(0)$ & $(2,1,2)$ & $(2,1)$, $(1,2)$ & $\mathcal{T}$ odd: $\bm{K}_1\otimes G'_2$ or $K_2\otimes\bm{G}'_1$\\
$M_3$, $M^{(1)}_3(-1)$ & $(3,0,3)$, $(2,1,3)$ & $(2,1)$, $(1,2)$ & $\mathcal{T}$ odd\\
$M^{(1)}_3(+1)$ & $(4,1,3)$ & $(2,1)$ & Helicity analysis required\\
$G^{(1)}_3(0)$ & $(3,1,3)$ & $(2,2)$ & $\mathcal{T}$ even\\
$Q_4$, $Q^{(1)}_4(-1)$ & $(4,0,4)$, $(3,1,4)$ & $(2,2)$ & Linearly polarized absorption and polarization-unresolved \\
& & & emission\\
\end{tabular}
\end{ruledtabular}
\end{table*}

\subsubsection{What is visible in which configuration}
Table~\ref{tab:chain} shows in which configurations the multipoles invisible in XAS acquire nonzero coefficients. Typical examples are as follows.
\begin{itemize}
\item $G_1$ (ferroaxial): $(l_X,l_A)=(2,2)$ is the antisymmetric rank-1 coupling of the quadrupole $K_2$ of the incident linear polarization and the quadrupole $G'_2\propto[\hat{\bm{k}}'\otimes\hat{\bm{k}}']^{(2)}$ of the emission direction.
It vanishes when the two principal axes coincide, so that the polarization and emission directions must be in a twisted configuration.
Both $K_2$ and $G'_2$ are $\mathcal{T}$ even, consistent with the $\mathcal{T}$-even $G_1$.
\item $T_2$ (magnetic toroidal quadrupole): $(l_X,l_A)=(1,2)$ is the product of circular dichroism ($\mathcal{T}$ odd) and the emission angular distribution ($\mathcal{T}$ even); the circular dichroism is measured resolved by emission direction.
\item $Q_4$ (electric hexadecapole): linearly polarized absorption and polarization-unresolved emission [$(l_X,l_A)=(2,2)$] give access to rank 4, which is out of reach in XAS.
\end{itemize}
All these examples rely on the alignment $l_A=2$.
Since $l_A\le2\min(l_2,j)$, there is no alignment at the $K$ and $L_2$ edges ($j=1/2$), and polarization-unresolved detection reveals no new multipoles there; the $L_3$ edge ($j=3/2$) or the $M_5$ edge ($j=5/2$) is required.

\subsubsection{Remark on the magnitude of expectation values}
A nonzero coefficient does not imply a finite expectation value. Within a single $J$ multiplet, the expectation values of $G_1$, $T_2$, and $G_3$ vanish, because a rank-$l$ Hermitian operator projected onto a $J$ multiplet has time-reversal parity restricted to $(-1)^l$.
In systems where $J$ is a good quantum number, such as $4f$ systems, these expectation values arise only from the crystal-field mixing of $J$ multiplets and are small~\cite{Kuramoto2009,Santini2009}; $5d$ band states or intermediate-coupling $5f$ states are more favorable.

\section{Selection rules and correspondence with existing theories}\label{sec:table}
In this section we collect the results of Secs.~\ref{sec:geom} and \ref{sec:rxes} into tables that show in which measurements each multipole can be observed, and we relate each multipole to the operators used in existing formulations.
The even-parity multipoles probed by the E1-E1 channel and the odd-parity multipoles probed by the E1-E2 channel are treated separately in Secs.~\ref{subsec:sel-even} and \ref{subsec:sel-odd}.
The E2-E2 channel also probes even-parity $Q$ and $M$ multipoles, up to rank 4, but it is weaker than E1-E1 by a factor of order $(kr_c)^2$, and its selection rules follow from the same rules of Sec.~\ref{subsec:PT}; we therefore do not tabulate it separately.
The tables are to be read as follows.
(i) The mark $\bigcirc$ means that the expansion coefficient of the multipole [Eq.~(\ref{eq:alpha}) for XAS and RXS, and Eq.~(\ref{eq:omegaar}) for RXES] is nonzero for at least one geometric tensor available in the measurement, and $\times$ means that it vanishes for all of them; in Table~\ref{tab:sel-odd}, $\bigcirc\mkern-13.5mu\circ\mkern4.5mu$ marks a nonzero coefficient for a component invisible in XAS and RXS.
A nonzero coefficient is a necessary condition for observation; whether the component can be separated from the others depends on the experimental configuration, e.g., on how many independent polarizations and directions are measured.
(ii) For RXES we assume the $L_3$ edge ($j=3/2$) followed by the E1 emission $3d_{5/2}\to2p_{3/2}$, for the reasons given in Sec.~\ref{subsec:newrules}.
(iii) The correspondence with existing operators is established by the agreement of rank, $(P,\mathcal{T})$ parities, and operator structure; normalizations and signs depend on the definitions in each reference and are not compared.

\subsection{E1-E1 channel (even parity)}\label{subsec:sel-even}
\subsubsection{Correspondence with the coupled tensors}
At the $L_{2,3}$ edges, the E1-E1 electronic tensor acts within the $d$ shell, and the multipoles are even in parity (Sec.~\ref{subsec:PT}).
van der Laan expressed the corresponding quantities by the coupled tensors $w^{xyz}$, which couple an orbital unit tensor of rank $x$ and a spin unit tensor of rank $y$ to the total rank $z$~\cite{vanderLaan1996,vanderLaan1998a}.
This is exactly the structure of the orthonormal basis $\hat{\mathcal{X}}^{(\kappa s)}_{lm}$ of Appendix~\ref{app:omega}, so that $w^{xyz}$ corresponds one to one to $\hat{X}^{(s)}_{lm}(k)$ with $\kappa=x$, $s=y$, and $l=z$, i.e., $k=x-z$.
For example, $w^{011}$ is the spin $\bm{\sigma}$, i.e., $M^{(1)}_1(-1)$, and $w^{211}$ is the anisotropic spin density $M^{(1)}_1(+1)$, which gives the $\langle T_z\rangle$ term.
Table~\ref{tab:sel-even} lists this correspondence together with the measurements in which each multipole is visible.
The pairs $(l_X,l_A)$ that give nonzero coefficients in RXES are listed separately in Table~\ref{tab:chain}.

\begin{table*}[tb]
\caption{Even-parity multipoles in the E1-E1 channel at the $L_3$ edge and their correspondence with van der Laan's coupled tensors $w^{xyz}$, existing sum rules, and observations.
CPL in XAS denotes circular dichroism ($l_X=1$), and LPL linear polarization ($l_X=0,2$). The pairs $(l_X,l_A)$ with nonzero coefficients in RXES are given in Table~\ref{tab:chain}.}
\label{tab:sel-even}
\begin{ruledtabular}
\begin{tabular}{lllcccc}
Multipole & $w^{xyz}$ & Physical quantity / existing sum rule & CPL & LPL & RXS & RXES\\
\hline
$Q_0$ & $w^{000}$ & Number of holes & $\bigcirc$ & $\bigcirc$ & $\bigcirc$ & $\bigcirc$\\
$Q^{(1)}_0(+1)\propto\bm{l}\cdot\bm{\sigma}$ & $w^{110}$ & Spin-orbit sum rule (branching ratio) & $\bigcirc$ & $\bigcirc$ & $\bigcirc$ & $\bigcirc$\\
$M_1\propto\bm{l}$ & $w^{101}$ & $\langle L_z\rangle$ (orbital sum rule) & $\bigcirc$ & $\times$ & $\bigcirc$ & $\bigcirc$\\
$M^{(1)}_1(-1)\propto\bm{\sigma}$ & $w^{011}$ & $\langle S_z\rangle$ (spin sum rule) & $\bigcirc$ & $\times$ & $\bigcirc$ & $\bigcirc$\\
$M^{(1)}_1(+1)$ & $w^{211}$ & $\langle T_z\rangle$ (magnetic anisotropic dipole term) & $\bigcirc$ & $\times$ & $\bigcirc$ & $\bigcirc$\\
$Q_2$, $Q^{(1)}_2(\mp1)$ & $w^{202}$, $w^{112}$, $w^{312}$ & Electric quadrupole (XLD) & $\times$ & $\bigcirc$ & $\bigcirc$ & $\bigcirc$\\
\hline
$G^{(1)}_1(0)\propto\bm{\sigma}\times\bm{l}$ & $w^{111}$ & Electric toroidal dipole & $\times$ & $\times$ & $\times$ & $\bigcirc$\\
$T^{(1)}_2(0)$ & $w^{212}$ & Magnetic toroidal quadrupole & $\times$ & $\times$ & $\times$ & $\bigcirc$\\
$M_3$, $M^{(1)}_3(\mp1)$ & $w^{303}$, $w^{213}$, $w^{413}$ & Magnetic octupole & $\times$ & $\times$ & $\times$ & $\bigcirc$\\
$G^{(1)}_3(0)$ & $w^{313}$ & Electric toroidal octupole & $\times$ & $\times$ & $\times$ & $\bigcirc$\\
$Q_4$, $Q^{(1)}_4(-1)$ & $w^{404}$, $w^{314}$ & Electric hexadecapole & $\times$ & $\times$ & $\times$ & $\bigcirc$\\
\end{tabular}
\end{ruledtabular}
\end{table*}

\subsubsection{Multipoles visible in XAS and RXS}
The upper part of Table~\ref{tab:sel-even} lists the multipoles visible in XAS.
Their rank is $l\le2$, because the E1-E1 geometric tensor $K_l$ has $l\le2$, and they are all of type $Q$ or $M$, because the terms with odd $k+s$ vanish for $l_1=l_2$ and a single shell (Sec.~\ref{subsec:PT}).
Circular dichroism ($\bm{K}_1$) probes the $\mathcal{T}$-odd multipoles of rank 1, and linear polarization ($K_0$, $K_2$) the $\mathcal{T}$-even multipoles of ranks 0 and 2.
These include all quantities appearing in the XMCD and XMLD sum rules~\cite{Thole1992,Carra1993}.
Since E1-E1 RXS probes the same electronic tensor $\hat{W}^{(11)}$ as XAS, it is restricted to the same multipoles; its advantage over XAS is that antiferroic orders become visible through the structure factor~\cite{Gibbs1988,Hannon1988,Murakami1998,Paolasini1999,Nakao2001,Paixao2002}.

\subsubsection{Multipoles visible only in RXES}
The lower part of Table~\ref{tab:sel-even} lists the multipoles that acquire nonzero coefficients only in RXES. They are of two kinds.
The first kind consists of the toroidal multipoles $G^{(1)}_1(0)$, $T^{(1)}_2(0)$, and $G^{(1)}_3(0)$ with odd $k+s$, which are forbidden in XAS by Rules I and II but allowed in RXES when the core analyzer has rank $l_A=1$ or 2 (Sec.~\ref{sec:rxes}).
The second kind consists of the multipoles of rank $l=3$ and 4 ($M_3$, $Q_4$, and their spinful partners), which exceed the maximum rank $l=2$ of E1-E1 XAS but are reached by the composite rank $l\in l_X\otimes l_A$ ($M_3$ and $Q_4$ are also visible in E2-E2 XAS).

\subsubsection{Separation of $\langle S_z\rangle$ and $\langle T_z\rangle$}
In the XMCD spin sum rule, the spin moment $\langle S_z\rangle$ and the magnetic anisotropic dipole term $\langle T_z\rangle$ appear only in a fixed combination in the collinear configuration~\cite{Carra1993,vanderLaan1998b}, so that XAS alone cannot separate them.
In the present language, $M^{(1)}_1(-1)$ and $M^{(1)}_1(+1)$ both enter the spinful combination $I^{(1)}$ of the $j_\pm$ edges, with the ratio of their coefficients fixed by Eq.~(\ref{eq:alpha}).
In RXES this ratio depends on $(l_X,l_A)$: relative to the XAS value, it is multiplied by 10 for $(l_X,l_A)=(0,1)$ and $(1,2)$, and by $2/11$ for $(2,1)$.
Measurements with different ratios therefore provide independent equations for the two expectation values.
For example, the circular dichroism in absorption ($l_X=1$) can be separated into the $l_A=0$ and $l_A=2$ parts by the emission angular distribution, and by combining the two parts, $M_1$ and $M^{(1)}_1(+1)$ can be eliminated to extract $M^{(1)}_1(-1)$, i.e., $\langle S_z\rangle$, alone.

\subsubsection{Relation to the expansion of van Veenendaal, Carra, and Thole}
VCT~\cite{vanVeenendaal1996} considered the rare-earth $L_3M_5$ resonance ($2p\to4f$ E2 absorption followed by $3d\to2p$ E1 emission).
They expanded the core-final-state RXES intensity integrated over the emission energy as a sum of products of geometric tensors $T^{(zz')r}$ and coupled tensors $\langle w^{(ab)r}\rangle$, and factorized the coefficients into excitation factors $C^{abrzz'}_{j_1}$ and de-excitation factors $B^{z'}_{j_1j_2}$.
This has the same structure as our recoupling formula~(\ref{eq:rxes}), and the correspondence of notation is given in Table~\ref{tab:vct}.

\begin{table*}[tb]
\caption{Correspondence between the notation of VCT and that of this paper.}
\label{tab:vct}
\begin{ruledtabular}
\begin{tabular}{lll}
VCT & This paper & Meaning\\
\hline
$j_1$, $j_2$ & $j$, $j'$ & Core levels in the intermediate and final states\\
$z$ & $l_X$ & Rank of the absorption geometric tensor\\
$z'$ & $l_A$ & Core analyzer rank (rank of the emission geometric tensor)\\
$r$ & $l$ & Total rank of the multipole\\
$w^{(ab)r}$ & $\hat{X}^{(s)}_{lm}(k)$ ($a=\kappa$, $b=s$) & Multipole\\
$T^{(zz')r}$ & $\mathcal{G}^{(l_X,l_A)}_{lm}$ & Composite geometric tensor\\
$C^{abrzz'}_{j_1}$, $B^{z'}_{j_1j_2}$ & $\alpha^{(l_X,l_A)}_{l,s,k}(j)$, $e_{l_A}(j,j')$ & Excitation and de-excitation coefficients\\
\end{tabular}
\end{ruledtabular}
\end{table*}

We have evaluated Eq.~(\ref{eq:omegaar}) under the same conditions as VCT and compared it with their table.
Within each $(z,z')r$, the ratios of the coefficients of different operators agree; the remaining differences are only the normalization of each operator and that of the geometric tensor for each $(z,z')r$ ($\bar{T}^{(zz')r}$ versus $\mathcal{G}^{(l_X,l_A)}_{lm}$).
VCT also noticed that ``only $w^{r1r}$ appears in the rows with odd $z+z'+r$.''
In our formulation this follows from Rules I and II: only $(\kappa,s)=(l,1)$ appears if $l_X+l_A+l$ is odd, and $(l,1)$ does not appear if it is even.
Since $w^{r1r}$ ($r=1,2,3$) corresponds to $(\kappa,s,l)=(r,1,r)$, i.e., $k=0$ and odd $k+s$, these terms are the toroidal multipoles $G^{(1)}_1(0)$, $T^{(1)}_2(0)$, and $G^{(1)}_3(0)$ in the lower part of Table~\ref{tab:sel-even}.
VCT, however, gave numerical tables only for a magnetized free ion (SO(2) symmetry) and did not discuss the physical meaning of the $w^{r1r}$ terms.
The present work extends their analysis in three respects.
First, the closed formula consisting of two $9j$ symbols and one $6j$ symbol generalizes the expansion to arbitrary $(l_c,j)$, to the E1-E1, E2-E2, and E1-E2 channels, and to different shells $L_1\neq L_2$.
Second, the $w^{r1r}$ terms are identified as electric and magnetic toroidal multipoles and related to $(P,\mathcal{T})$ and crystal symmetry, and Rules I and II explain why they are forbidden in XAS and allowed in RXES.
Third, the analysis is extended to the odd-parity multipoles of the E1-E2 channel (Sec.~\ref{subsec:sel-odd}).

\subsubsection{Relation to previous RXES studies}
Besides VCT, several studies have extracted multipoles from the angular dependence of resonant x-ray emission.
Fukui \textit{et al.} showed for Gd $L_3$ absorption followed by $3d\to2p$ emission that magnetic circular dichroism survives even when the incident beam is perpendicular to the magnetization, provided that the emission direction is varied; the intensity is proportional to $\sin\theta_1\sin2\theta_2$, where $\theta_1$ and $\theta_2$ are the angles of the incident and emission directions from the magnetization~\cite{Fukui2001}.
In our language this is the pair $(l_X,l_A)=(1,2)$, i.e., the combination of circular dichroism in absorption and the emission angular distribution.
Fukui \textit{et al.} observed the $l=1$ (magnetization) component of this pair, which also contains $T_2$ ($l=2$) and $M_3$ ($l=3$).
Braicovich \textit{et al.} and Borgatti \textit{et al.} expanded the angular dependence of the integrated intensity for $L_{2,3}$ absorption and $3s\to2p$ emission in $3d$ transition metals (core-final-state channel) in coupled multipoles within the fast-collision approximation, and derived sum rules that extract ground-state multipoles up to rank 4~\cite{Braicovich2002,Braicovich2003,Borgatti2004}.
They also used, in the form of angular dependence, the fact that the $l_A=2$ component survives without analyzing the emitted polarization when the emission direction is fixed.
Mizumaki \textit{et al.} related the coupled tensors in the RXES-MCD sum rule for the same $3s\to2p$ emission to the complete multipole basis, and showed that in rutile-type altermagnets the XAS-MCD cancels out owing to the antiferroic magnetic dipoles, whereas the RXES-MCD survives owing to the ferroic magnetic octupole~\cite{Mizumaki2026}.
It is thus already known that RXES reveals multipoles of higher rank than XAS and that its sum rules can be written in the complete multipole basis.
The new aspects of the present work are
(i) a closed formula for the expansion coefficients for arbitrary $(l_c,j)$ and for the E1-E1, E2-E2, and E1-E2 channels, rather than sum rules for a specific edge;
(ii) the identification of the components forbidden in XAS but appearing in RXES as toroidal multipoles, and their relation to $(P,\mathcal{T})$ and crystal symmetry;
(iii) the selection rules formulated as Rules I and II;
(iv) the extension to the E1-E2 channel (odd-parity multipoles); and
(v) a unified description within the same ``geometric tensor $\times$ electronic tensor'' framework as XAS, RXS, and RIXS.

\subsection{E1-E2 channel (odd parity)}\label{subsec:sel-odd}
\subsubsection{Absorption geometric tensors}
In the E1-E2 channel, the absorption geometric tensor $S_{l_X}$ ($l_X=1,2,3$) is always $P$ odd, so that the coupled multipoles have odd parity.
Since $S_{l_X}$ depends only on the incident light, it is common to XAS and to the absorption step of RXES.
Of the components listed in Table~\ref{tab:geomPT}, the $\mathcal{T}$-even $S^{(-)}_{1,3}$ vanish in absorption owing to the transversality condition (Sec.~\ref{subsec:PT}), and the four components in Table~\ref{tab:Sa} remain.

\begin{table*}[tb]
\caption{$\mathcal{T}$ parity and incident polarization of the E1-E2 absorption geometric tensor $S_{l_X}$ ($P$ odd)~\cite{Goulon1998,Goulon2002,Kubota2004}.}
\label{tab:Sa}
\begin{ruledtabular}
\begin{tabular}{cclll}
$l_X$ & $\mathcal{T}$ & Incident polarization & XAS & Multipole\\
\hline
1 & odd & Contains a polar\-iza\-tion-independent part ($\propto\hat{\bm{k}}$) & XM$\chi$D & $T_1$\\
2 & even & Circular (helicity difference) & XNCD & $G_2$\\
2 & odd & Linear & Non\-recip\-ro\-cal XMLD & $M_2$\\
3 & odd & Unpolarized and linear & XM$\chi$D & $T_3$\\
\end{tabular}
\end{ruledtabular}
\end{table*}

Which of them contributes depends on the incident polarization.
Circular dichroism (the difference between the two helicities) selects the $\mathcal{T}$-even $l_X=2$ component.
Unpolarized light selects the $\mathcal{T}$-odd $l_X=1$ and 3 components; the $\mathcal{T}$-odd $l_X=2$ component vanishes in this case, because it is the rank-2 part of $[\hat{\bm{k}}\otimes\hat{\bm{k}}]^{(2)}\otimes\hat{\bm{k}}$.
Linear polarization gives the $\mathcal{T}$-odd components with $l_X=1$, 2, and 3.

\subsubsection{Rank and type of the multipoles in RXES}
In Table~\ref{tab:sel-odd} we consider RXES with polarization-unresolved emission, which requires no polarization analysis of the emitted x rays and already reveals new multipoles; helicity-resolved emission ($l_A=1$, $\mathcal{T}$ odd) can be treated by the same rules.
In this case, the absorption tensor is combined with the emission tensor $G'_2\propto[\hat{\bm{k}}'\otimes\hat{\bm{k}}']^{(2)}$ (Sec.~\ref{subsec:emgeom}).
Since $G'_2$ is $P$ even and $\mathcal{T}$ even, the composite geometric tensor $[S_{l_X}\otimes G'_2]^{(l)}_m$ has the same $(P,\mathcal{T})$ as $S_{l_X}$, whereas its rank extends to $l\in l_X\otimes2$, i.e., $|l_X-2|\le l\le l_X+2$.
For odd-parity multipoles, the rank and the $\mathcal{T}$ parity fix the type: a $\mathcal{T}$-even multipole is $G$ for even rank and $Q$ for odd rank, and a $\mathcal{T}$-odd multipole is $M$ for even rank and $T$ for odd rank.
Combining these rules with the incident polarizations above, we find:
\begin{itemize}
\item circular dichroism ($l_X=2$, $\mathcal{T}$ even) gives $l=0,\dots,4$, i.e., $G_0$, $Q_1$, $G_2$, $Q_3$, and $G_4$;
\item unpolarized light ($l_X=1,3$, $\mathcal{T}$ odd) gives $l=1,\dots,5$, i.e., $T_1$, $M_2$, $T_3$, $M_4$, and $T_5$;
\item linear polarization ($l_X=1,2,3$, $\mathcal{T}$ odd) gives $l=0,\dots,5$, i.e., $M_0$, $T_1$, $M_2$, $T_3$, $M_4$, and $T_5$.
\end{itemize}
$Q_5$ does not appear, because it would require the $\mathcal{T}$-even $l_X=3$ component, which vanishes.
Evaluating Eq.~(\ref{eq:omegaar}) for d (E1)--f (E2) hybridization, which we take as an example because it allows the largest $\kappa$ ($\kappa\le5$) and hence all the ranks above, confirms that all of these combinations have nonzero coefficients (for d--p hybridization, $l=5$ vanishes because $\kappa\le3$).
Since Rule II does not apply to E1-E2 ($l_1\neq l_1'$), several $(\kappa,s)$ contribute to each $l$.
For comparison, E1-E2 RXS has geometric tensors of rank $l=1,2,3$ only, and both $\mathcal{T}$ parities are available for $\bm{k}'\neq\bm{k}$; it therefore probes $Q_1$, $T_1$, $G_2$, $M_2$, $Q_3$, and $T_3$.
The resulting selection rules are summarized in Table~\ref{tab:sel-odd}, together with the correspondence with existing formulations.

\begin{table*}[tb]
\caption{Multipoles in the E1-E2 channel and their correspondence with existing effective operators (Goulon \textit{et al.} and CJM~\cite{Goulon2003,Carra2003,Carra2000}).
RXES refers to the E1--E2(E1) and E2--E1(E1) terms at the $L_3$ edge (E2 absorption on one of the amplitude and its complex conjugate, E1 emission on both), with polarization-unresolved emission ($l_A=2$), separated by incident polarization. The valence states are a d (E1)--f (E2) hybrid. $\bigcirc\mkern-13.5mu\circ\mkern4.5mu$ denotes components invisible in XAS and RXS.}
\label{tab:sel-odd}
\begin{ruledtabular}
\begin{tabular}{lcccccccp{0.27\textwidth}}
 & & & & & \multicolumn{3}{c}{RXES E1--E2(E1), $l_A=2$} & \\
\cline{6-8}
Multipole & XNCD & XM$\chi$D & Nonrecipr.\ XMLD & RXS & Circ.\ dichroism & Unpolarized & Linear & Existing operator / remarks\\
\hline
$G_0$ & $\times$ & $\times$ & $\times$ & $\times$ & $\bigcirc\mkern-13.5mu\circ\mkern4.5mu$ & $\times$ & $\times$ & Chirality\\
$M_0$ & $\times$ & $\times$ & $\times$ & $\times$ & $\times$ & $\times$ & $\bigcirc\mkern-13.5mu\circ\mkern4.5mu$ & \\
$Q_1$ & $\times$ & $\times$ & $\times$ & $\bigcirc$ & $\bigcirc$ & $\times$ & $\times$ & $T^{(1,+1)}\equiv0$ (transversality)\\
$T_1$ & $\times$ & $\bigcirc$ & $\times$ & $\bigcirc$ & $\times$ & $\bigcirc$ & $\bigcirc$ & $\Omega^{(1,-1)}$ (anapole)\\
$G_2$ & $\bigcirc$ & $\times$ & $\times$ & $\bigcirc$ & $\bigcirc$ & $\times$ & $\times$ & $N^{(2,+1)}=[\bm{L}\otimes\bm{\Omega}]^{(2)}$\\
$M_2$ & $\times$ & $\times$ & $\bigcirc$ & $\bigcirc$ & $\times$ & $\bigcirc$ & $\bigcirc$ & $W^{(2,-1)}=[\bm{L}\otimes\bm{n}]^{(2)}$\\
$Q_3$ & $\times$ & $\times$ & $\times$ & $\bigcirc$ & $\bigcirc$ & $\times$ & $\times$ & $T^{(3,+1)}\equiv0$ (transversality)\\
$T_3$ & $\times$ & $\bigcirc$ & $\bigcirc$ & $\bigcirc$ & $\times$ & $\bigcirc$ & $\bigcirc$ & $\Gamma^{(3,-1)}$\\
$G_4$ & $\times$ & $\times$ & $\times$ & $\times$ & $\bigcirc\mkern-13.5mu\circ\mkern4.5mu$ & $\times$ & $\times$ & \\
$M_4$ & $\times$ & $\times$ & $\times$ & $\times$ & $\times$ & $\bigcirc\mkern-13.5mu\circ\mkern4.5mu$ & $\bigcirc\mkern-13.5mu\circ\mkern4.5mu$ & \\
$Q_5$ & $\times$ & $\times$ & $\times$ & $\times$ & $\times$ & $\times$ & $\times$ & $\mathcal{T}$-even $l_X=3$ vanishes\\
$T_5$ & $\times$ & $\times$ & $\times$ & $\times$ & $\times$ & $\bigcirc\mkern-13.5mu\circ\mkern4.5mu$ & $\bigcirc\mkern-13.5mu\circ\mkern4.5mu$ & d--f hybridization only\\
\end{tabular}
\end{ruledtabular}
\end{table*}

\subsubsection{Correspondence with existing theories}
For the E1-E2 interference, Carra, Jerez, and Marri (CJM) and Goulon \textit{et al.} used effective operators constructed from $\bm{n}=\bm{r}/r$ and $\bm{L}$~\cite{Carra2003,Marri2004,Goulon2003,Carra2000}, and Di Matteo \textit{et al.} used a classification of scattering tensors by $(P,\mathcal{T})$~\cite{DiMatteo2005}.
Di Matteo's rank-$l$ tensors $F^{(l\pm)}$ correspond to the rank-$l$ $\mathcal{T}$-even ($+$) and $\mathcal{T}$-odd ($-$) multipoles of this paper; their polar and axial toroidal tensors, as well as Goulon's toroidal and antitoroidal operators, correspond to the magnetic toroidal ($T$) and electric toroidal ($G$) multipoles, respectively.
The XAS columns of Table~\ref{tab:sel-odd} follow from Table~\ref{tab:Sa}.
XNCD~\cite{Goulon1998,Natoli1998} probes $G_2$, because its geometric tensor is $S^{(+)}_2\sim[\bm{K}_1\otimes\bm{k}^+]$ ($\mathcal{T}$ even).
XM$\chi$D~\cite{Goulon2002,Kubota2004,Sessoli2015}, the difference between $\pm\bm{k}$, probes $T_1$ and $T_3$, and nonreciprocal XMLD~\cite{Hayashida2026} probes $M_2$ and $T_3$.
$Q_1$ and $Q_3$ vanish in XAS owing to the transversality condition, which is also the origin of the relations $T^{(1,+1)}=T^{(3,+1)}\equiv0$ in Goulon's table; they become visible in RXS, where $\bm{k}'\neq\bm{k}$, or in RXES, where the emission direction provides an additional vector.
In general, $\mathcal{T}$-even components are extracted by the difference upon helicity reversal, and $\mathcal{T}$-odd components by the difference upon reversal of $\bm{k}$ (or of the magnetic domain).

\subsubsection{What does XNCD measure?}
CJM interpreted XNCD in terms of effective operators such as $\langle l_zt_z\rangle$~\cite{Carra2003,Carra2000}, whereas Di Matteo \textit{et al.} reinterpreted it as a nonmagnetic electric toroidal quadrupole~\cite{DiMatteo2005}.
In the present formulation, the XNCD geometric tensor $S^{(+)}_2$ couples through $\hat{W}^{(-)}_2$ to the complete multipole basis of $G_2$ with the expansion coefficient $\alpha$.
Therefore XNCD measures $G_2$ itself, and $l_zt_z$ is positioned as an effective operator that has the same matrix elements as $G_2$ between shells of different parity.

\subsubsection{Multipoles newly accessible by RXES}
The components marked $\bigcirc\mkern-13.5mu\circ\mkern4.5mu$ in Table~\ref{tab:sel-odd} are invisible in both XAS and RXS.
If circular dichroism is measured resolved by emission direction (without analyzing the emitted polarization), the chirality $G_0$ and the electric toroidal hexadecapole $G_4$ acquire nonzero coefficients in principle, together with the polarity $Q_1$ and $Q_3$, which are invisible in XAS.
$G_0$ is visible neither in XAS, where XNCD probes only $G_2$, nor in E1-E2 RXS, whose geometric tensors have $l\ge1$.
Similarly, unpolarized or linearly polarized incident light gives access to the $\mathcal{T}$-odd $M_4$ and $T_5$, and linear polarization also to $M_0$.

\section{Summary}\label{sec:summary}
We have presented a unified description of resonant x-ray spectroscopy in terms of the complete multipole basis.
Within the fast-collision and idealized-scattering-length approximations, the amplitudes and intensities of XAS, RXS, RIXS, and RXES are all written as scalar products of geometric tensors, which are fixed by the experimental configuration, and electronic tensors, which are determined by the material [Eqs.~(\ref{eq:scalar}) and (\ref{eq:rxes})].
The electronic tensors are expanded in the complete multipole basis, and the expansion coefficients are given in closed form by $6j$ and $9j$ symbols [Eqs.~(\ref{eq:alpha}) and (\ref{eq:omegaar})].

The $(P,\mathcal{T})$ parities of the geometric tensors determine those of the multipoles to which they couple.
As a result, only $Q$ and $M$ are visible in the E1-E1 and E2-E2 channels, whereas the E1-E2 channel probes odd-parity multipoles of all four types $Q$, $M$, $T$, and $G$.
Combining the intensities at the $j_\pm$ edges further yields sum rules that separate the spinless and spinful components for all four types of multipoles.

In RXES, the emission process acts as an analyzer of the orientation ($l_A=1$) and alignment ($l_A=2$) of the core hole.
Consequently, the toroidal multipoles $G_1$, $T_2$, and $G_3$, which are forbidden in XAS, as well as rank-4 multipoles acquire nonzero coefficients, under conditions fixed by the parity rules of the two $9j$ symbols (Rules I and II).
That RXES reveals higher-rank multipoles is itself known~\cite{Braicovich2003,Borgatti2004}; the new aspects of this work are the closed formula for the expansion coefficients, the identification of the components forbidden in XAS with toroidal multipoles, and the extension to the E1-E2 channel.

Finally, the XMCD and XMLD sum rules, van der Laan's coupled tensors, the effective operators of Carra, Jerez, and Marri and of Goulon, the classification of Di Matteo, and the VCT expansion are all positioned as specific components of the complete multipole basis.
In particular, XNCD measures the electric toroidal quadrupole $G_2$, and the $w^{r1r}$ terms of VCT are the toroidal multipoles $G_1$, $T_2$, and $G_3$.

\section*{Acknowledgments}
The authors thank Yuichi Yamasaki, Norimasa Sasabe, Takayuki Uozumi, and Rikuto Oiwa for fruitful discussions.
This research was supported by JSPS KAKENHI Grant Numbers JP26K22299 and JP26K00661.

\section*{Data Availability}
No data were created or analyzed in this article.

\appendix

\section{Derivation of the Kramers--Heisenberg formula}\label{app:KHD}
The interaction between electrons of charge $-e$ and light is, in the Coulomb gauge,
\begin{align}
H_{\rm int}=\sum_n\left[\frac{e}{mc}\bm{A}(\bm{r}_n)\cdot\bm{p}_n+\frac{e^2}{2mc^2}\bm{A}(\bm{r}_n)^2\right],
\end{align}
where the interaction between spin and magnetic field is dropped because it is smaller by a factor of order $\hbar\omega/mc^2$.
Expanding the vector potential as
\begin{align}
\bm{A}(\bm{r})=\sum_{\bm{k}\bm{\epsilon}}\sqrt{\frac{2\pi\hbar c^2}{V\omega}}
\left(\bm{\epsilon}\,a_{\bm{k}\bm{\epsilon}}e^{i\bm{k}\cdot\bm{r}}+\bm{\epsilon}^*a^\dagger_{\bm{k}\bm{\epsilon}}e^{-i\bm{k}\cdot\bm{r}}\right),
\end{align}
the operators absorbing a photon $(\bm{k},\bm{\epsilon})$ and emitting a photon $(\bm{k}',\bm{\epsilon}')$ are proportional to $O(\bm{k},\bm{\epsilon})=\sum_n\bm{\epsilon}\cdot\bm{p}_n e^{i\bm{k}\cdot\bm{r}_n}$ and $O^\dagger(\bm{k}',\bm{\epsilon}')$, respectively; $\bm{\epsilon}\cdot\bm{p}$ and $e^{i\bm{k}\cdot\bm{r}}$ commute because $\bm{\epsilon}\cdot\bm{k}=0$.
Taking the $\bm{A}^2$ term to first order and the $\bm{A}\cdot\bm{p}$ term to second order, the scattering length is~\cite{Blume1985}
\begin{align}
&
f=r_0\biggl[(\bm{\epsilon}'^*\cdot\bm{\epsilon})\braket{f|\sum_ne^{i(\bm{k}-\bm{k}')\cdot\bm{r}_n}|i}
\notag\\&\quad
-\frac{1}{m}\sum_m
\frac{\braket{f|O^\dagger(\bm{k}',\bm{\epsilon}')|m}\braket{m|O(\bm{k},\bm{\epsilon})|i}}{E_i+\hbar\omega-E_m+i\Gamma_m/2}
\notag\\&\quad\quad
-\frac{1}{m}\sum_m\frac{\braket{f|O(\bm{k},\bm{\epsilon})|m}\braket{m|O^\dagger(\bm{k}',\bm{\epsilon}')|i}}{E_i-\hbar\omega'-E_m}
\biggr],
\end{align}
where the conventions for the overall sign and the sign of $i\Gamma_m/2$ differ among references.
The first term is Thomson scattering, and the third term corresponds to the time ordering in which the photon is emitted first; neither resonates at the absorption edge.
Keeping only the resonant second term, replacing $O\to im\omega_{mi}t$ and $O^\dagger\to-im\omega_{mf}t^\dagger$ by the long-wavelength expansion of Appendix~\ref{app:multipole} ($\hbar\omega_{mi}=E_m-E_i$, $\hbar\omega_{mf}=E_m-E_f$), and setting $\omega_{mi}\simeq\omega$ and $\omega_{mf}\simeq\omega'$ near resonance, we obtain $f_{\rm res}\simeq-r_0m\omega\omega'F_{fi}$ with Eq.~(\ref{eq:KHD}).

\section{Long-wavelength expansion and the E1 and E2 transition operators}\label{app:multipole}
\subsection{E1 and E2}
We expand $e^{i\bm{k}\cdot\bm{r}}\simeq1+i\bm{k}\cdot\bm{r}$.
For the first term, $\bm{p}=(im/\hbar)[H_0,\bm{r}]$ holds for the one-electron Hamiltonian $H_0=\bm{p}^2/2m+V(\bm{r})$, so that
\begin{align}
\braket{m|\bm{\epsilon}\cdot\bm{p}|i}=im\omega_{mi}\braket{m|\bm{\epsilon}\cdot\bm{r}|i},
\end{align}
which gives the E1 operator $t_1=\bm{\epsilon}\cdot\bm{r}$.
The second term splits into symmetric and antisymmetric parts,
\begin{align}
&
(\bm{k}\cdot\bm{r})(\bm{\epsilon}\cdot\bm{p})
=\frac{1}{2}\bigl[(\bm{k}\cdot\bm{r})(\bm{\epsilon}\cdot\bm{p})+(\bm{\epsilon}\cdot\bm{r})(\bm{k}\cdot\bm{p})\bigr]
\notag\\&\hspace{4cm}
+\frac{1}{2}(\bm{k}\times\bm{\epsilon})\cdot\bm{\ell},
\end{align}
with $\bm{\ell}=\bm{r}\times\bm{p}$.
Using $\bm{\epsilon}\cdot\bm{k}=0$, the symmetric part equals $(im/2\hbar)[H_0,(\bm{\epsilon}\cdot\bm{r})(\bm{k}\cdot\bm{r})]$, and together with the factor $i$ of the expansion its matrix element becomes $im\omega_{mi}\braket{m|(i/2)(\bm{\epsilon}\cdot\bm{r})(\bm{k}\cdot\bm{r})|i}$, which gives the E2 operator $t_2=(i/2)(\bm{\epsilon}\cdot\bm{r})(\bm{k}\cdot\bm{r})$.
The antisymmetric part represents the magnetic dipole (M1) transition; since $\bm{\ell}$ does not act on radial functions, its matrix elements between core and valence shells vanish by the orthogonality of radial functions $\int R_vR_cr^2dr=0$ (different shells with the same azimuthal quantum number) or by the angular selection rule.

\subsection{Spherical components}
The spherical components of a vector are $a_{\pm1}=\mp(a_x\pm ia_y)/\sqrt{2}$ and $a_0=a_z$, and their coupling is $[\bm{a}\otimes\bm{b}]^{(l)}_m=\sum_{m_1m_2}C^{lm}_{1m_1,1m_2}a_{m_1}b_{m_2}$.
Since the inner product is $\bm{a}\cdot\bm{b}=\sum_q(-1)^qa_{-q}b_q$, we have $t_1=\sum_q(-1)^q\epsilon_{-q}r_q$ and $\hat{Q}^{(\mathrm{orb})}_{1q}=\sqrt{4\pi/3}\,rY_{1q}=r_q$.
For E2 we use the identity for four vectors
\begin{align}
(\bm{a}\cdot\bm{c})(\bm{b}\cdot\bm{d})=\sum_{l'=0}^{2}(-1)^{l'}\sum_q(-1)^q[\bm{a}\otimes\bm{b}]^{(l')}_{-q}[\bm{c}\otimes\bm{d}]^{(l')}_q
\end{align}
with $\bm{a}=\bm{\epsilon}$, $\bm{b}=\bm{k}$, and $\bm{c}=\bm{d}=\bm{r}$.
The $l'=0$ component is proportional to $\bm{\epsilon}\cdot\bm{k}=0$, and the $l'=1$ component vanishes because $[\bm{r}\otimes\bm{r}]^{(1)}\propto\bm{r}\times\bm{r}=0$; only $l'=2$ survives. Furthermore,
\begin{align}
[\bm{r}\otimes\bm{r}]^{(2)}_q=\sqrt{\frac{2}{3}}\,r^2\sqrt{\frac{4\pi}{5}}Y_{2q}=\sqrt{\frac{2}{3}}\,\hat{Q}^{(\mathrm{orb})}_{2q},
\end{align}
as can be checked from $\sqrt{2/3}\,[z^2-(x^2+y^2)/2]$ for $q=0$, so that
\begin{align}
t_2=\frac{i}{2}\sqrt{\frac{2}{3}}\sum_q(-1)^q[\bm{\epsilon}\otimes\bm{k}]^{(2)}_{-q}\hat{Q}^{(\mathrm{orb})}_{2q},
\end{align}
which gives Eq.~(\ref{eq:tl}).

\subsection{Hermitian conjugate}
Using $(\hat{Q}^{(\mathrm{orb})}_{lq})^\dagger=(-1)^q\hat{Q}^{(\mathrm{orb})}_{l,-q}$,
\begin{align}
t_l^\dagger&=c_l^*\sum_q(-1)^q(g^{(l)}_{-q})^*(-1)^q\hat{Q}^{(\mathrm{orb})}_{l,-q}
=c_l^*\sum_q(g^{(l)}_q)^*\hat{Q}^{(\mathrm{orb})}_{lq}
\notag\\
&=c_l^*\sum_q(-1)^q\bar{g}^{(l)}_{-q}\hat{Q}^{(\mathrm{orb})}_{lq},
\end{align}
where $\bar{g}_q=(-1)^q(g_{-q})^*$. For a vector, $\bar{a}_q$ equals the spherical component of the complex-conjugate vector $\bm{a}^*$.
For the rank-2 tensor $[\bm{a}\otimes\bm{b}]^{(2)}$, the symmetry of Clebsch--Gordan coefficients gives $\overline{[\bm{a}\otimes\bm{b}]^{(2)}}_q=[\bm{a}^*\otimes\bm{b}^*]^{(2)}_q$, and since $\bm{k}'$ is real, $\bar{g}'^{(2)}_q=[\bm{\epsilon}'^*\otimes\bm{k}']^{(2)}_q$.
The E2 emission operator $t_2^\dagger$ is $-(i/2)(\bm{\epsilon}'^*\cdot\bm{r})(\bm{k}'\cdot\bm{r})$, in agreement with that obtained from the first-order term $-i\bm{k}'\cdot\bm{r}$ of $e^{-i\bm{k}'\cdot\bm{r}}$.

\section{Expression of the projectors}\label{app:proj}
The one-electron operator $\bm{l}\cdot\bm{\sigma}=2\bm{l}\cdot\bm{s}$ has eigenvalues
\begin{align}
\bm{l}\cdot\bm{\sigma}&=j(j+1)-l_c(l_c+1)-\frac{3}{4}
\notag\\
&=\begin{cases}l_c & (j=j_+),\\ -(l_c+1) & (j=j_-).\end{cases}
\end{align}
Since $\hat{P}_{j_+}$ is the linear function of $\bm{l}\cdot\bm{\sigma}$ that equals 1 in the eigenspace with eigenvalue $l_c$ and 0 in that with $-(l_c+1)$,
\begin{align}
\hat{P}_{j_+}=\frac{\bm{l}\cdot\bm{\sigma}+(l_c+1)}{l_c+(l_c+1)},\qquad
\hat{P}_{j_-}=\frac{l_c-\bm{l}\cdot\bm{\sigma}}{l_c+(l_c+1)},
\end{align}
which gives Eq.~(\ref{eq:Ppm}). It follows that $\hat{P}_{j_+}+\hat{P}_{j_-}=1$ and $l_c\hat{P}_{j_+}-(l_c+1)\hat{P}_{j_-}=\bm{l}\cdot\bm{\sigma}$.

\section{Derivation of the scalar-product form}\label{app:scalar}
Equations~(\ref{eq:scalar}) and (\ref{eq:Wexp}) are obtained from Eq.~(\ref{eq:master}) in three steps:
(i) recombine the polarization and wave-vector factor $\bar{g}'^{(l_2)}_{-m_2}g^{(l_1)}_{-m_1}$ and the operator $\hat{Q}^{(\mathrm{orb})}_{l_2m_2}\hat{P}_j\hat{Q}^{(\mathrm{orb})}_{l_1m_1}$ into rank $l$;
(ii) eliminate the core using its full occupation and write the result as a one-body valence operator (this Appendix);
(iii) decompose $\hat{P}_j$ into the ``1'' and $\bm{l}\cdot\bm{\sigma}$ parts and expand in the complete multipole basis (Appendix~\ref{app:omega}).
The $6j$ symbol in the coefficient~(\ref{eq:alpha}) arises from the decomposition of $\hat{P}_j$, and the $9j$ symbol from the recoupling from the core to the valence shell.

\subsection{Recombination of ranks}
For two pairs of spherical tensors, $(a,A)$ of rank $l_2$ and $(b,B)$ of rank $l_1$, the orthogonality of Clebsch--Gordan coefficients and $C^{lm}_{l_2,-q_2;l_1,-q_1}=(-1)^{l_2+l_1-l}C^{l,-m}_{l_2q_2,l_1q_1}$ give
\begin{align}
&
\sum_{q_1q_2}(-1)^{q_2+q_1}a_{-q_2}b_{-q_1}A_{q_2}B_{q_1}
\notag\\&\quad
=\sum_{lm}(-1)^{l_2+l_1+l+m}[a\otimes b]^{(l)}_{-m}[A\otimes B]^{(l)}_m,
\end{align}
where the order of $A$ and $B$ is kept. We apply this to Eq.~(\ref{eq:master}) with $a=\bar{g}'^{(l_2)}$, $b=g^{(l_1)}$, $A=\hat{Q}^{(\mathrm{orb})}_{l_2}$, and $B=\hat{P}_j\hat{Q}^{(\mathrm{orb})}_{l_1}$.

\subsection{Elimination of the core}
We write one-body operators in second quantization, with $c_{jm_c}$ for the orbitals of core level 1 and $a_\mu$ for the valence orbitals.
Since the core is fully occupied in $\ket{i}$ and $\ket{f}$, only the part of the operator that goes from the valence through the core back to the valence survives, and
\begin{align}
&
\braket{f|\hat{Q}_{l_2q_2}\hat{P}_j\hat{Q}_{l_1q_1}|i}
=\sum_{m_c\mu\mu'}\braket{jm_c|\hat{Q}_{l_2q_2}|\mu'}\braket{\mu|\hat{Q}_{l_1q_1}|jm_c}
\notag\\&\hspace{4.5cm}\times
\braket{f|a_{\mu'}a^\dagger_\mu|i},
\end{align}
where $c^\dagger_{jm_c}c_{jm_c}\ket{i}=\ket{i}$ has been used. From $a_{\mu'}a^\dagger_\mu=\delta_{\mu\mu'}-a^\dagger_\mu a_{\mu'}$,
the first term survives only for $\ket{f}=\ket{i}$ and gives the value $F^{(0)}$ for completely empty valence states (only $l=0$, since it is a trace over the valence space). The second term is
$-\sum_{\mu\mu'}(\hat{Q}_{l_1q_1}\hat{P}_j\hat{Q}_{l_2q_2})_{\mu\mu'}\braket{f|a^\dagger_\mu a_{\mu'}|i}$.
Finally, interchanging the order of coupling by $C^{lm}_{l_2q_2,l_1q_1}=(-1)^{l_2+l_1-l}C^{lm}_{l_1q_1,l_2q_2}$, the phase $(-1)^{l_2+l_1+l}$ cancels the phase of the recombination.
We thus obtain Eq.~(\ref{eq:scalar}) with the electronic tensor
\begin{align}
&
\hat{W}^{(l_1l_2)}_{lm}(j)=\sum_{\mu\mu'}[W^{(l_1l_2)}_{lm}(j)]_{\mu\mu'}\,a^\dagger_\mu a_{\mu'},
\notag\\&
[W^{(l_1l_2)}_{lm}(j)]_{\mu\mu'}=\sum_{m_cm_1m_2}C^{lm}_{l_1m_1,l_2m_2}
\notag\\&\hspace{2cm}\times
\braket{\mu|\hat{Q}^{(\mathrm{orb})}_{l_1m_1}|jm_c}\braket{jm_c|\hat{Q}^{(\mathrm{orb})}_{l_2m_2}|\mu'}.
\label{eq:Wdef}
\end{align}
The recombination identity and the elimination of the core have also been verified numerically in a small Fock space.

\section{Expansion coefficients of the electronic tensor}\label{app:omega}
\subsection{Orthonormal basis}
In the derivation we use the orthonormal basis obtained by coupling orbital and spin unit tensors,
\begin{align}
\hat{\mathcal{X}}^{(\kappa s)}_{lm}(L_1,L_2)=\sum_{\mu\mu'}\bigl[u^{(\kappa)}(L_1,L_2)\otimes u^{(s)}\bigr]^{(l)}_{m;\mu\mu'}a^\dagger_\mu a_{\mu'}.
\end{align}
Here
\begin{align}
\braket{L_1M_1|u^{(\kappa)}_\xi|L_2M_2}=\sqrt{\frac{2\kappa+1}{2L_1+1}}\,C^{L_1M_1}_{\kappa\xi,L_2M_2}
\end{align}
is the orbital unit tensor, and $u^{(s)}$ is the unit tensor defined similarly in spin space, with $\sqrt{2}\,u^{(0)}=1$ and $\sqrt{2}\,u^{(1)}_\eta=-\sigma_\eta$.
Since the orbital multipoles are written as $\hat{X}^{(\mathrm{orb})}_{\kappa}=\braket{L_1\|\hat{X}^{(\mathrm{orb})}_\kappa\|L_2}\,u^{(\kappa)}/\sqrt{2\kappa+1}$, Eq.~(\ref{eq:Xdef}) becomes
\begin{align}
\hat{X}^{(s)}_{lm}(k)=\frac{i^{s+k}(-1)^s\sqrt{2}\,\braket{L_1\|\hat{X}^{(\mathrm{orb})}_\kappa\|L_2}}{\sqrt{2\kappa+1}}\,\hat{\mathcal{X}}^{(\kappa s)}_{lm}(L_1,L_2).
\label{eq:XcalX}
\end{align}

\subsection{Expansion of the projector}
In the core space $l_c\otimes1/2$, $\hat{P}_j$ is a scalar and is expanded as
\begin{align}
&
\hat{P}_j=\sum_{s=0,1}p_s(j)\,\bigl[u^{(s)}(l_c,l_c)\otimes u^{(s)}\bigr]^{(0)},
\notag\\&
p_s(j)=(-1)^{l_c+j+\frac{1}{2}+s}(2j+1)\sqrt{2s+1}\begin{Bmatrix}l_c&l_c&s\\ \frac{1}{2}&\frac{1}{2}&j\end{Bmatrix}.
\end{align}
The $s=0$ term is the ``1'' part and the $s=1$ term the $\bm{l}\cdot\bm{\sigma}$ part, in agreement with Eq.~(\ref{eq:Ppm}).

\subsection{Recoupling of the orbital part}
Since the transition operators do not act on spin, the spin part $u^{(s)}$ is carried over to the valence side unchanged.
For the orbital part, the product of three operators, $\hat{Q}_{l_1}$ ($l_c\to L_1$), $u^{(s)}$ ($l_c\to l_c$), and $\hat{Q}_{l_2}$ ($L_2\to l_c$), is recoupled from the pair $(l_1\otimes l_2)^{(l)}$ and $s$ to $(\kappa\otimes s)^{(l)}$. The coefficient is a $9j$ symbol:
\begin{align}
&
\hat{W}^{(l_1l_2)}_{lm}(j)=\sum_{\kappa s}\omega^{(l_1l_2)}_{\kappa sl}(j)\,\hat{\mathcal{X}}^{(\kappa s)}_{lm}(L_1,L_2),
\notag\\&
\omega^{(l_1l_2)}_{\kappa sl}(j)=p_s(j)\,(-1)^{L_1+L_2+l}\sqrt{2\kappa+1}
\begin{Bmatrix}l_1&l_2&l\\ l_c&l_c&s\\ L_1&L_2&\kappa\end{Bmatrix}
\notag\\&\hspace{3cm}\times
\braket{L_1\|\hat{Q}_{l_1}\|l_c}\braket{l_c\|\hat{Q}_{l_2}\|L_2}.
\end{align}
Rewriting $\hat{\mathcal{X}}$ in terms of $\hat{X}^{(s)}_{lm}(k)$ by Eq.~(\ref{eq:XcalX}),
\begin{align}
\alpha^{(l_1l_2)}_{l,s,k}(j)=\frac{(-1)^s\sqrt{2\kappa+1}}{\sqrt{2}\,i^{s+k}\braket{L_1\|\hat{X}^{(\mathrm{orb})}_\kappa\|L_2}}\,\omega^{(l_1l_2)}_{\kappa sl}(j),
\end{align}
which gives Eq.~(\ref{eq:alpha}).
We have numerically verified that the directly computed $\hat{W}$ agrees with Eq.~(\ref{eq:Wexp}) for E1-E1 and E2-E2 at the $L_{2,3}$ edges, E1-E1 at the $M_{4,5}$ edges, and E1-E2 at the $K$ and $L$ edges.

\subsection{Symmetry of the $9j$ symbol}
For $l_1=l_2$ and $L_1=L_2$, the first and second columns of the $9j$ symbol are identical.
Under interchange of two columns the $9j$ symbol is multiplied by $(-1)^{\Sigma}$, where $\Sigma$ is the sum of all its entries; here the parity of $\Sigma$ equals that of $l+s+\kappa$, i.e., of $k+s$.
Hence the $9j$ symbol vanishes for odd $k+s$.

\section{Derivation of the geometric tensors}\label{app:geom}
\subsection{E1-E1}
Direct calculation with spherical components gives the rank-0 and rank-1 couplings $[\bm{a}\otimes\bm{b}]^{(0)}=-\bm{a}\cdot\bm{b}/\sqrt{3}$ and $[\bm{a}\otimes\bm{b}]^{(1)}=(i/\sqrt{2})\,\bm{a}\times\bm{b}$.
Since the spherical components of $\bar{\bm{\epsilon}}'$ are those of $\bm{\epsilon}'^*$ (Appendix~\ref{app:multipole}), we obtain $K_0$ and $\bm{K}_1$.
For rank 2, computing $[\bm{a}\otimes\bm{b}]^{(2)}_0=\sqrt{2/3}\,[a_zb_z-(a_xb_x+a_yb_y)/2]$ and the other components directly from Clebsch--Gordan coefficients and rewriting them in terms of the symmetric traceless part $\mathcal{S}_{ab}$ gives $K_{2m}$ in Eq.~(\ref{eq:K}).

\subsection{E2-E2}
We use the recoupling of four vectors
\begin{align}
&
\bigl[[\bm{A}\otimes\bm{B}]^{(2)}\otimes[\bm{C}\otimes\bm{D}]^{(2)}\bigr]^{(l)}_m
=\sum_{l_\epsilon l_k}5\sqrt{(2l_\epsilon+1)(2l_k+1)}
\notag\\&\hspace{5mm}\times
\begin{Bmatrix}1&1&2\\ 1&1&2\\ l_\epsilon&l_k&l\end{Bmatrix}
\bigl[[\bm{A}\otimes\bm{C}]^{(l_\epsilon)}\otimes[\bm{B}\otimes\bm{D}]^{(l_k)}\bigr]^{(l)}_m
\end{align}
with $\bm{A}=\bm{\epsilon}'^*$, $\bm{B}=\bm{k}'$, $\bm{C}=\bm{\epsilon}$, and $\bm{D}=\bm{k}$.

\subsection{E1-E2 and E2-E1}
Using the recoupling of three vectors
\begin{align}
&
\bigl[\bm{A}\otimes[\bm{B}\otimes\bm{C}]^{(2)}\bigr]^{(l)}_m
=\sum_{l_\epsilon}(-1)^{l+1}\sqrt{5(2l_\epsilon+1)}\begin{Bmatrix}1&1&l_\epsilon\\ 1&l&2\end{Bmatrix}
\notag\\&\hspace{3.5cm}\times
\bigl[[\bm{A}\otimes\bm{B}]^{(l_\epsilon)}\otimes\bm{C}\bigr]^{(l)}_m
\end{align}
with $\bm{A}=\bm{\epsilon}'^*$, $\bm{B}=\bm{\epsilon}$, and $\bm{C}=\bm{k}$, we obtain $G^{(12)}_l$.
For $G^{(21)}_l$, we first use the symmetry of Clebsch--Gordan coefficients $C^{lm}_{l_2m_1,l_1m_2}=(-1)^{l_2+l_1-l}C^{lm}_{l_1m_2,l_2m_1}$ to write
$[[\bm{A}\otimes\bm{k}']^{(2)}\otimes\bm{B}]^{(l)}_m=(-1)^{l+1}[\bm{B}\otimes[\bm{A}\otimes\bm{k}']^{(2)}]^{(l)}_m$, apply the same recoupling, and restore the order by $[\bm{B}\otimes\bm{A}]^{(l_\epsilon)}=(-1)^{l_\epsilon}[\bm{A}\otimes\bm{B}]^{(l_\epsilon)}$; an extra phase $(-1)^{l_\epsilon+l+1}$ remains.

\subsection{E1-E2 coupling}
Setting $c_2=ic$ with $c=1/\sqrt{6}$, we have $c^*_1c_2=ic$ and $c^*_2c_1=-ic$. Together with $G^{(12)}=S^{(+)}+S^{(-)}$ and $G^{(21)}=S^{(+)}-S^{(-)}$,
\begin{align}
&
c^*_1c_2\,G^{(12)}_{l,-m}\hat{W}^{(21)}_{lm}+c^*_2c_1\,G^{(21)}_{l,-m}\hat{W}^{(12)}_{lm}
\notag\\&\quad
=c\Bigl[S^{(+)}_{l,-m}\,i\bigl(\hat{W}^{(21)}_{lm}-\hat{W}^{(12)}_{lm}\bigr)
\notag\\&\hspace{3cm}
+i\,S^{(-)}_{l,-m}\bigl(\hat{W}^{(21)}_{lm}+\hat{W}^{(12)}_{lm}\bigr)\Bigr]
\notag\\
&\quad=\sqrt{2}\,c\Bigl[S^{(+)}_{l,-m}\hat{W}^{(-)}_{lm}+i\,S^{(-)}_{l,-m}\hat{W}^{(+)}_{lm}\Bigr],
\end{align}
for each $m$, with $\sqrt{2}\,c=1/\sqrt{3}$; multiplying by $(-1)^m$ and summing over $m$ gives the E1-E2 part of Eq.~(\ref{eq:Fchannel}).
These recouplings and the coupling formula have also been verified numerically.

\section{Derivation of the RXES recoupling formula}\label{app:rxes}
\subsection{Operator form of the intensity}
Using the part of the emission operator $t^\dagger_{l_2}$ that transfers an electron from core level 2 to core level 1 and summing over the final states (with a hole in core level 2), we obtain, with the absorption operator $t=\sum_{l_1}t_{l_1}(\bm{k},\bm{\epsilon})$,
\begin{align}
&
\sum_f\braket{i|t^\dagger\hat{P}_jt_{l_2}|f}\braket{f|t^\dagger_{l_2}\hat{P}_jt|i}
=\braket{i|t^\dagger\,\hat{A}\,t|i},
\notag\\&\qquad
\hat{M}_{\nu\nu'}=\sum_{m_c'}\braket{\nu|t^\dagger_{l_2}|j'm_c'}\braket{j'm_c'|t_{l_2}|\nu'},
\end{align}
where $\hat{A}=\hat{P}_j\hat{M}\hat{P}_j$ is the core analyzer of Eq.~(\ref{eq:Adef}). $\hat{M}$ transfers the hole in core level 1 from orbital $\nu$ to $\nu'$ and can be written as a one-electron matrix in core level 1.
The rest is the same as in Appendix~\ref{app:scalar}: $a_{\mu'}a^\dagger_\mu=\delta_{\mu\mu'}-a^\dagger_\mu a_{\mu'}$ gives
$\braket{i|t^\dagger\hat{A}t|i}=\text{const}-\sum_{\mu\mu'}(t\,\hat{A}\,t^\dagger)_{\mu\mu'}\braket{i|a^\dagger_\mu a_{\mu'}|i}$,
where $t$ takes matrix elements from core level 1 to the valence and $t^\dagger$ from the valence to core level 1.

\subsection{Expansion of the core analyzer}
Substituting $t_{l_2}=c_{l_2}\sum_q(-1)^qg'_{-q}\hat{Q}_{l_2q}$ and its conjugate and using the recombination of Appendix~\ref{app:scalar},
\begin{align}
\hat{M}=|c_{l_2}|^2\sum_{l_Am_A}(-1)^{l_A+m_A}G'_{l_A,-m_A}\,[\hat{Q}_{l_2}\otimes\hat{P}_{j'}\hat{Q}_{l_2}]^{(l_A)}_{m_A}.
\end{align}
Projecting onto the $j$ multiplet, the Wigner--Eckart theorem gives $\hat{P}_j[\hat{Q}_{l_2}\otimes\hat{P}_{j'}\hat{Q}_{l_2}]^{(l_A)}_{m_A}\hat{P}_j=e_{l_A}(j,j')\hat{U}^{(l_A)}_{m_A}$, where $e_{l_A}$ is the product of two reduced matrix elements and a $6j$ symbol.

\subsection{Composition of geometries}
Recombining the absorption side as in Appendix~\ref{app:scalar}, the geometric factor becomes the product of $(-1)^{m_X} G_{l_X,-m_X}$ and $(-1)^{l_A+m_A}G'_{l_A,-m_A}$.
Coupling these two into $[G_{l_X}\otimes G'_{l_A}]^{(l)}_m$ and coupling the electronic operators in the same order, the symmetry of Clebsch--Gordan coefficients leaves the phase $(-1)^{l_X+l}$, and Eq.~(\ref{eq:rxes}) follows.

\subsection{Expansion in the complete multipole basis}
The coefficient expanding $\hat{U}^{(l_A)}$ in the orbital and spin unit tensors of the core, $[u^{(x)}\otimes u^{(s)}]^{(l_A)}$, is the first $9j$ symbol;
the coefficient transferring the orbital part $u^{(x)}$ to the valence $u^{(\kappa)}$ by the absorption operators is the second $9j$ symbol;
and the coefficient recoupling $(l_X,l_A)\to l$ into $(\kappa,s)\to l$ is the $6j$ symbol.
For $l_A=0$, the $6j$ symbol enforces $x=s$ and $l=l_X$, and Eq.~(\ref{eq:alpha}) is recovered.
The conversion from the coefficients in the orthonormal basis to the expansion coefficients $\alpha$ is the same as in Appendix~\ref{app:omega}.

\subsection{Numerical checks}
We have numerically verified the following:
the expansion of the core analyzer (polarization unresolved and helicity resolved);
the agreement of the formula with many-body calculations of the intensity in a small Fock space (core $p$, core $s$, valence $s$);
the recoupling of Eq.~(\ref{eq:rxes}) for general elliptic polarizations and emission directions;
Eq.~(\ref{eq:omegaar}) for E1-E1, E2-E2, and E1-E2 ($L_1\neq L_2$) at the $L_3$, $L_2$, and $M_5$ edges;
the reduction to Eq.~(\ref{eq:alpha}) for $l_A=0$; and the enumeration in Table~\ref{tab:chain}.
We have also compared the coefficients of Eq.~(\ref{eq:omegaar}) with those in the table of VCT~\cite{vanVeenendaal1996}, and checked the separation of $\langle S_z\rangle$ and $\langle T_z\rangle$ and the parity rules used in the comparison with VCT (Sec.~\ref{subsec:sel-even}).

\bibliography{ref}

@article{Kusunose2020,
  author  = {H. Kusunose and R. Oiwa and S. Hayami},
  title   = {Complete Multipole Basis Set for Single-Centered Electron Systems},
  journal = {J. Phys. Soc. Jpn.},
  volume  = {89},
  pages   = {104704},
  year    = {2020},
  doi     = {10.7566/JPSJ.89.104704}
}

@article{Hayami2018,
  author  = {S. Hayami and M. Yatsushiro and Y. Yanagi and H. Kusunose},
  title   = {Classification of atomic-scale multipoles under crystallographic point groups and application to linear response tensors},
  journal = {Phys. Rev. B},
  volume  = {98},
  pages   = {165110},
  year    = {2018},
  doi     = {10.1103/PhysRevB.98.165110}
}

@article{Thole1992,
  author  = {B. T. Thole and P. Carra and F. Sette and G. van der Laan},
  title   = {X-ray circular dichroism as a probe of orbital magnetization},
  journal = {Phys. Rev. Lett.},
  volume  = {68},
  pages   = {1943},
  year    = {1992},
  doi     = {10.1103/PhysRevLett.68.1943}
}

@article{Carra1993,
  author  = {P. Carra and B. T. Thole and M. Altarelli and X. Wang},
  title   = {X-ray circular dichroism and local magnetic fields},
  journal = {Phys. Rev. Lett.},
  volume  = {70},
  pages   = {694},
  year    = {1993},
  doi     = {10.1103/PhysRevLett.70.694}
}

@article{vanderLaan1996,
  author  = {G. van der Laan and B. T. Thole},
  title   = {X-ray-absorption sum rules in $jj$-coupled operators and ground-state moments of actinide ions},
  journal = {Phys. Rev. B},
  volume  = {53},
  pages   = {14458},
  year    = {1996},
  doi     = {10.1103/PhysRevB.53.14458}
}

@article{Yamasaki2025,
  author  = {Y. Yamasaki and Y. Ishii and N. Sasabe},
  title   = {Sum rules for {X}-ray circular and linear dichroism based on complete magnetic multipole basis},
  journal = {Sci. Technol. Adv. Mater.},
  volume  = {26},
  pages   = {2513217},
  year    = {2025},
  doi     = {10.1080/14686996.2025.2513217}
}

@article{Natoli1998,
  author  = {C. R. Natoli and Ch. Brouder and Ph. Sainctavit and J. Goulon and Ch. Goulon-Ginet and A. Rogalev},
  title   = {Calculation of {X}-ray natural circular dichroism},
  journal = {Eur. Phys. J. B},
  volume  = {4},
  pages   = {1},
  year    = {1998},
  doi     = {10.1007/s100510050344}
}

@article{Carra2000,
  author  = {P. Carra and R. Benoist},
  title   = {X-ray natural circular dichroism},
  journal = {Phys. Rev. B},
  volume  = {62},
  pages   = {R7703},
  year    = {2000},
  doi     = {10.1103/PhysRevB.62.R7703}
}

@article{Carra2003,
  author  = {P. Carra and A. Jerez and I. Marri},
  title   = {X-ray dichroism in noncentrosymmetric crystals},
  journal = {Phys. Rev. B},
  volume  = {67},
  pages   = {045111},
  year    = {2003},
  doi     = {10.1103/PhysRevB.67.045111}
}

@article{Goulon2003,
  author  = {J. Goulon and A. Rogalev and F. Wilhelm and C. Goulon-Ginet and P. Carra and I. Marri and Ch. Brouder},
  title   = {X-ray optical activity: Applications of sum rules},
  journal = {JETP},
  volume  = {97},
  pages   = {402},
  year    = {2003},
  doi     = {10.1134/1.1609001}
}

@article{DiMatteo2005,
  author  = {S. {Di Matteo} and Y. Joly and C. R. Natoli},
  title   = {Detection of electromagnetic multipoles by x-ray spectroscopies},
  journal = {Phys. Rev. B},
  volume  = {72},
  pages   = {144406},
  year    = {2005},
  doi     = {10.1103/PhysRevB.72.144406}
}

@article{Kubota2004,
  author  = {M. Kubota and T. Arima and Y. Kaneko and J. P. He and X. Z. Yu and Y. Tokura},
  title   = {X-ray directional dichroism of a polar ferrimagnet},
  journal = {Phys. Rev. Lett.},
  volume  = {92},
  pages   = {137401},
  year    = {2004},
  doi     = {10.1103/PhysRevLett.92.137401}
}

@article{Carra1994,
  author  = {P. Carra and B. T. Thole},
  title   = {Anisotropic x-ray anomalous diffraction and forbidden reflections},
  journal = {Rev. Mod. Phys.},
  volume  = {66},
  pages   = {1509},
  year    = {1994},
  doi     = {10.1103/RevModPhys.66.1509}
}

@article{Blume1985,
  author  = {M. Blume},
  title   = {Magnetic scattering of x rays},
  journal = {J. Appl. Phys.},
  volume  = {57},
  pages   = {3615},
  year    = {1985},
  doi     = {10.1063/1.335023}
}

@article{Hannon1988,
  author  = {J. P. Hannon and G. T. Trammell and M. Blume and D. Gibbs},
  title   = {X-Ray Resonance Exchange Scattering},
  journal = {Phys. Rev. Lett.},
  volume  = {61},
  pages   = {1245},
  year    = {1988},
  note    = {Erratum: Phys. Rev. Lett. 62, 2644 (1989)},
  doi     = {10.1103/PhysRevLett.61.1245}
}

@article{Luo1993,
  author  = {J. Luo and G. T. Trammell and J. P. Hannon},
  title   = {Scattering operator for elastic and inelastic resonant x-ray scattering},
  journal = {Phys. Rev. Lett.},
  volume  = {71},
  pages   = {287},
  year    = {1993},
  doi     = {10.1103/PhysRevLett.71.287}
}

@article{Marri2004,
  author  = {I. Marri and P. Carra},
  title   = {Scattering operators for {E1-E2} x-ray resonant diffraction},
  journal = {Phys. Rev. B},
  volume  = {69},
  pages   = {113101},
  year    = {2004},
  doi     = {10.1103/PhysRevB.69.113101}
}

@article{Lovesey1996,
  author  = {S. W. Lovesey},
  title   = {A theoretical framework for dichroism and the resonance-enhanced scattering of x-rays by magnetic materials: {II}. {Q}uadrupolar absorption events},
  journal = {J. Phys.: Condens. Matter},
  volume  = {8},
  pages   = {11009},
  year    = {1996},
  doi     = {10.1088/0953-8984/8/50/025}
}

@article{Lovesey1997,
  author  = {S. W. Lovesey and E. Balcar},
  title   = {A theoretical framework for absorption (dichroism) and the resonance-enhanced scattering of x-rays by magnetic materials: {I}},
  journal = {J. Phys.: Condens. Matter},
  volume  = {9},
  pages   = {4237},
  year    = {1997},
  doi     = {10.1088/0953-8984/9/20/020}
}

@article{Lovesey2005,
  author  = {S. W. Lovesey and E. Balcar and K. S. Knight and J. {Fern\'andez Rodr\'{\i}guez}},
  title   = {Electronic properties of crystalline materials observed in {X}-ray diffraction},
  journal = {Phys. Rep.},
  volume  = {411},
  pages   = {233},
  year    = {2005},
  doi     = {10.1016/j.physrep.2005.01.003}
}

@article{vanVeenendaal1996,
  author  = {M. van Veenendaal and P. Carra and B. T. Thole},
  title   = {X-ray resonant {R}aman scattering in the rare earths},
  journal = {Phys. Rev. B},
  volume  = {54},
  pages   = {16010},
  year    = {1996},
  doi     = {10.1103/PhysRevB.54.16010}
}

@article{Ament2011,
  author  = {L. J. P. Ament and M. van Veenendaal and T. P. Devereaux and J. P. Hill and J. van den Brink},
  title   = {Resonant inelastic x-ray scattering studies of elementary excitations},
  journal = {Rev. Mod. Phys.},
  volume  = {83},
  pages   = {705},
  year    = {2011},
  doi     = {10.1103/RevModPhys.83.705}
}

@book{deGroot2008,
  author    = {F. de Groot and A. Kotani},
  title     = {Core Level Spectroscopy of Solids},
  publisher = {CRC Press},
  address   = {Boca Raton},
  year      = {2008}
}

@book{Stohr2006,
  author    = {J. St\"ohr and H. C. Siegmann},
  title     = {Magnetism: From Fundamentals to Nanoscale Dynamics},
  publisher = {Springer},
  address   = {Berlin},
  year      = {2006}
}

@article{vanderLaan2014,
  author  = {G. van der Laan and A. I. Figueroa},
  title   = {X-ray magnetic circular dichroism---{A} versatile tool to study magnetism},
  journal = {Coord. Chem. Rev.},
  volume  = {277--278},
  pages   = {95},
  year    = {2014}
}

@article{Thole1985,
  author  = {B. T. Thole and G. van der Laan and G. A. Sawatzky},
  title   = {Strong magnetic dichroism predicted in the {M}$_{4,5}$ x-ray absorption spectra of magnetic rare-earth materials},
  journal = {Phys. Rev. Lett.},
  volume  = {55},
  pages   = {2086},
  year    = {1985}
}

@article{vanderLaan1986,
  author  = {G. van der Laan and B. T. Thole and G. A. Sawatzky and J. B. Goedkoop and J. C. Fuggle and J.-M. Esteva and R. Karnatak and J. P. Remeika and H. A. Dabkowska},
  title   = {Experimental proof of magnetic x-ray dichroism},
  journal = {Phys. Rev. B},
  volume  = {34},
  pages   = {6529},
  year    = {1986}
}

@article{Schutz1987,
  author  = {G. Sch\"utz and W. Wagner and W. Wilhelm and P. Kienle and R. Zeller and R. Frahm and G. Materlik},
  title   = {Absorption of circularly polarized x rays in iron},
  journal = {Phys. Rev. Lett.},
  volume  = {58},
  pages   = {737},
  year    = {1987}
}

@article{Carra1990,
  author  = {P. Carra and M. Altarelli},
  title   = {Dichroism in the x-ray absorption spectra of magnetically ordered systems},
  journal = {Phys. Rev. Lett.},
  volume  = {64},
  pages   = {1286},
  year    = {1990}
}

@article{Chen1995,
  author  = {C. T. Chen and Y. U. Idzerda and H.-J. Lin and N. V. Smith and G. Meigs and E. Chaban and G. H. Ho and E. Pellegrin and F. Sette},
  title   = {Experimental confirmation of the x-ray magnetic circular dichroism sum rules for iron and cobalt},
  journal = {Phys. Rev. Lett.},
  volume  = {75},
  pages   = {152},
  year    = {1995}
}

@article{Kuiper1993,
  author  = {P. Kuiper and B. G. Searle and P. Rudolf and L. H. Tjeng and C. T. Chen},
  title   = {X-ray magnetic dichroism of antiferromagnet {Fe}$_2${O}$_3$: {The} orientation of magnetic moments observed by {Fe} 2$p$ x-ray absorption spectroscopy},
  journal = {Phys. Rev. Lett.},
  volume  = {70},
  pages   = {1549},
  year    = {1993}
}

@article{Goulon1998,
  author  = {J. Goulon and C. Goulon-Ginet and A. Rogalev and V. Gotte and C. Malgrange and C. Brouder and C. R. Natoli},
  title   = {X-ray natural circular dichroism in a uniaxial gyrotropic single crystal of {LiIO}$_3$},
  journal = {J. Chem. Phys.},
  volume  = {108},
  pages   = {6394},
  year    = {1998}
}

@article{Goulon2002,
  author  = {J. Goulon and A. Rogalev and F. Wilhelm and C. Goulon-Ginet and P. Carra and D. Cabaret and C. Brouder},
  title   = {X-ray magnetochiral dichroism: {A} new spectroscopic probe of parity nonconserving magnetic solids},
  journal = {Phys. Rev. Lett.},
  volume  = {88},
  pages   = {237401},
  year    = {2002}
}

@article{Sessoli2015,
  author  = {R. Sessoli and M.-E. Boulon and A. Caneschi and M. Mannini and L. Poggini and F. Wilhelm and A. Rogalev},
  title   = {Strong magneto-chiral dichroism in a paramagnetic molecular helix observed by hard {X}-rays},
  journal = {Nat. Phys.},
  volume  = {11},
  pages   = {69},
  year    = {2015}
}

@article{Hayashida2026,
  author  = {T. Hayashida and K. Matsumoto and K. Arakawa and Y. Joly and S. {Di Matteo} and K. Tamasaku and Y. Tanaka and T. Kimura},
  title   = {Electric-field-induced x-ray nonreciprocal dichroism in hematite},
  journal = {Phys. Rev. X},
  volume  = {16},
  pages   = {041015},
  year    = {2026}
}

@article{Gibbs1988,
  author  = {D. Gibbs and D. R. Harshman and E. D. Isaacs and D. B. McWhan and D. Mills and C. Vettier},
  title   = {Polarization and resonance properties of magnetic x-ray scattering in holmium},
  journal = {Phys. Rev. Lett.},
  volume  = {61},
  pages   = {1241},
  year    = {1988}
}

@article{Dmitrienko1983,
  author  = {V. E. Dmitrienko},
  title   = {Forbidden reflections due to anisotropic {X}-ray susceptibility of crystals},
  journal = {Acta Crystallogr. A},
  volume  = {39},
  pages   = {29},
  year    = {1983}
}

@article{Dmitrienko2005,
  author  = {V. E. Dmitrienko and K. Ishida and A. Kirfel and E. N. Ovchinnikova},
  title   = {Polarization anisotropy of {X}-ray atomic factors and `forbidden' resonant reflections},
  journal = {Acta Crystallogr. A},
  volume  = {61},
  pages   = {481},
  year    = {2005}
}

@book{Murakami2017,
  editor    = {Y. Murakami and S. Ishihara},
  title     = {Resonant X-Ray Scattering in Correlated Systems},
  series    = {Springer Tracts in Modern Physics},
  volume    = {269},
  publisher = {Springer},
  address   = {Berlin},
  year      = {2017}
}

@article{Kotani2001,
  author  = {A. Kotani and S. Shin},
  title   = {Resonant inelastic x-ray scattering spectra for electrons in solids},
  journal = {Rev. Mod. Phys.},
  volume  = {73},
  pages   = {203},
  year    = {2001}
}

@article{Carra1995,
  author  = {P. Carra and M. Fabrizio and B. T. Thole},
  title   = {High resolution x-ray resonant {Raman} scattering},
  journal = {Phys. Rev. Lett.},
  volume  = {74},
  pages   = {3700},
  year    = {1995}
}

@article{Krisch1995,
  author  = {M. H. Krisch and C. C. Kao and F. Sette and W. A. Caliebe and K. H\"am\"al\"ainen and J. B. Hastings},
  title   = {Evidence for a quadrupolar excitation channel at the {L}$_{\rm III}$ edge of gadolinium by resonant inelastic x-ray scattering},
  journal = {Phys. Rev. Lett.},
  volume  = {74},
  pages   = {4931},
  year    = {1995}
}

@article{Glatzel2005,
  author  = {P. Glatzel and U. Bergmann},
  title   = {High resolution 1$s$ core hole {X}-ray spectroscopy in 3$d$ transition metal complexes---electronic and structural information},
  journal = {Coord. Chem. Rev.},
  volume  = {249},
  pages   = {65},
  year    = {2005}
}

@article{Fukui2001,
  author  = {K. Fukui and H. Ogasawara and A. Kotani and T. Iwazumi and H. Shoji and T. Nakamura},
  title   = {Magnetic circular dichroism of resonant x-ray emission spectroscopy in longitudinal and transverse geometries},
  journal = {J. Phys. Soc. Jpn.},
  volume  = {70},
  pages   = {3457},
  year    = {2001}
}

@article{Braicovich2002,
  author  = {L. Braicovich and G. van der Laan and G. Ghiringhelli and A. Tagliaferri and N. B. Brookes},
  title   = {Magnetic circular dichroism in x-ray resonant {Raman} scattering in perpendicular geometry from {CoFe}$_2${O}$_4$ and {Co} metal: {A} comparison of valence and inner-shell channels},
  journal = {Phys. Rev. B},
  volume  = {66},
  pages   = {174435},
  year    = {2002}
}

@article{Murakami1998,
  author  = {Y. Murakami and J. P. Hill and D. Gibbs and M. Blume and I. Koyama and M. Tanaka and H. Kawata and T. Arima and Y. Tokura and K. Hirota and Y. Endoh},
  title   = {Resonant x-ray scattering from orbital ordering in {LaMnO}$_3$},
  journal = {Phys. Rev. Lett.},
  volume  = {81},
  pages   = {582},
  year    = {1998}
}

@article{Paolasini1999,
  author  = {L. Paolasini and C. Vettier and F. de Bergevin and F. Yakhou and D. Mannix and A. Stunault and W. Neubeck and M. Altarelli and M. Fabrizio and P. A. Metcalf and J. M. Honig},
  title   = {Orbital occupancy order in {V}$_2${O}$_3$: {Resonant} x-ray scattering results},
  journal = {Phys. Rev. Lett.},
  volume  = {82},
  pages   = {4719},
  year    = {1999}
}

@article{Nakao2001,
  author  = {H. Nakao and K. Magishi and Y. Wakabayashi and Y. Murakami and K. Koyama and K. Hirota and Y. Endoh and S. Kunii},
  title   = {Antiferro-quadrupole ordering of {CeB}$_6$ studied by resonant x-ray scattering},
  journal = {J. Phys. Soc. Jpn.},
  volume  = {70},
  pages   = {1857},
  year    = {2001}
}

@article{Paixao2002,
  author  = {J. A. Paix{\~a}o and others},
  title   = {Triple-$\vec q$ octupolar ordering in {NpO}$_2$},
  journal = {Phys. Rev. Lett.},
  volume  = {89},
  pages   = {187202},
  year    = {2002}
}

@article{Kuramoto2009,
  author  = {Y. Kuramoto and H. Kusunose and A. Kiss},
  title   = {Multipole orders and fluctuations in strongly correlated electron systems},
  journal = {J. Phys. Soc. Jpn.},
  volume  = {78},
  pages   = {072001},
  year    = {2009}
}

@article{Santini2009,
  author  = {P. Santini and S. Carretta and G. Amoretti and R. Caciuffo and N. Magnani and G. H. Lander},
  title   = {Multipolar interactions in $f$-electron systems: {The} paradigm of actinide dioxides},
  journal = {Rev. Mod. Phys.},
  volume  = {81},
  pages   = {807},
  year    = {2009}
}

@article{Arima2005,
  author  = {T. Arima and J.-H. Jung and M. Matsubara and M. Kubota and J.-P. He and Y. Kaneko and Y. Tokura},
  title   = {Resonant magnetoelectric x-ray scattering in {GaFeO}$_3$: {Observation} of ordering of toroidal moments},
  journal = {J. Phys. Soc. Jpn.},
  volume  = {74},
  pages   = {1419},
  year    = {2005}
}

@article{Scagnoli2011,
  author  = {V. Scagnoli and U. Staub and Y. Bodenthin and R. A. de Souza and M. Garc{\'\i}a-Fern{\'a}ndez and M. Garganourakis and A. T. Boothroyd and D. Prabhakaran and S. W. Lovesey},
  title   = {Observation of orbital currents in {CuO}},
  journal = {Science},
  volume  = {332},
  pages   = {696},
  year    = {2011}
}

@article{Spaldin2008,
  author  = {N. A. Spaldin and M. Fiebig and M. Mostovoy},
  title   = {The toroidal moment in condensed-matter physics and its relation to the magnetoelectric effect},
  journal = {J. Phys.: Condens. Matter},
  volume  = {20},
  pages   = {434203},
  year    = {2008}
}

@article{Hayami2024,
  author  = {S. Hayami and H. Kusunose},
  title   = {Unified description of electronic orderings and cross correlations by complete multipole representation},
  journal = {J. Phys. Soc. Jpn.},
  volume  = {93},
  pages   = {072001},
  year    = {2024}
}

@article{vanderLaan1998a,
  author  = {G. van der Laan},
  title   = {Angular momentum sum rules for x-ray absorption},
  journal = {Phys. Rev. B},
  volume  = {57},
  pages   = {112},
  year    = {1998}
}

@article{vanderLaan1998b,
  author  = {G. van der Laan},
  title   = {Relation between the angular dependence of magnetic x-ray dichroism and anisotropic ground-state moments},
  journal = {Phys. Rev. B},
  volume  = {57},
  pages   = {5250},
  year    = {1998}
}

@article{Braicovich2003,
  author  = {L. Braicovich and A. Tagliaferri and G. van der Laan and G. Ghiringhelli and N. B. Brookes},
  title   = {Sum rules in x-ray resonant {Raman} scattering: {Recovering} the {Co} ground state information in {CoFe}$_2${O}$_4$ as a test case},
  journal = {Phys. Rev. Lett.},
  volume  = {90},
  pages   = {117401},
  year    = {2003}
}

@article{Borgatti2004,
  author  = {F. Borgatti and G. Ghiringhelli and P. Ferriani and G. Ferrari and G. van der Laan and C. M. Bertoni},
  title   = {Sum rules for resonant inelastic x-ray scattering: {Explicit} form and angular dependence in perpendicular geometry},
  journal = {Phys. Rev. B},
  volume  = {69},
  pages   = {134420},
  year    = {2004}
}

@article{Mizumaki2026,
  author  = {Mizumaki, M. and Sasabe, N. and Uozumi, T. and Oiwa, R. and Kusunose, H.},
  title   = {Detection of ferroic octupole ordering in d-wave altermagnetic rutile-type compounds},
  journal = {Phys. Rev. B},
  volume  = {113},
  pages   = {235105},
  year    = {2026},
  doi     = {10.1103/d9r5-8hy8}
}

@article{Kramers1925,
  author  = {H. A. Kramers and W. Heisenberg},
  title   = {{\"U}ber die {S}treuung von {S}trahlung durch {A}tome},
  journal = {Z. Phys.},
  volume  = {31},
  pages   = {681},
  year    = {1925},
  doi     = {10.1007/BF02980624}
}

@article{Dirac1927,
  author  = {P. A. M. Dirac},
  title   = {The quantum theory of dispersion},
  journal = {Proc. R. Soc. Lond. A},
  volume  = {114},
  pages   = {710},
  year    = {1927},
  doi     = {10.1098/rspa.1927.0071}
}

@article{Juhin2019,
  author  = {A. Juhin and S. P. Collins and Y. Joly and M. Diaz-Lopez and K. Kvashnina and P. Glatzel and C. Brouder and F. de Groot},
  title   = {Measurement of $f$ orbital hybridization in rare earths through electric dipole-octupole interference in x-ray absorption spectroscopy},
  journal = {Phys. Rev. Materials},
  volume  = {3},
  pages   = {120801},
  year    = {2019},
  doi     = {10.1103/PhysRevMaterials.3.120801}
}

\end{document}